\ifdefined\AddToHook\else
  \newcommand{\AddToHook}[2]{\AtBeginDocument{#2}}
\fi
\documentclass{optica-article}
\journal{opticajournal}
\articletype{Research Article}

\usepackage{amsmath,mathtools,graphicx,booktabs,physics,mathrsfs}
\usepackage{placeins}
\usepackage{float}
\usepackage{cleveref}

\newcommand{\be}{\begin{equation}}
\newcommand{\bea}{\begin{equation}\begin{aligned}}
\newcommand{\ee}{\end{equation}}
\newcommand{\eea}{\end{aligned}\end{equation}}
\newcommand{\id}{\mathbb{I}}
\newcommand{\diag}{\mathrm{diag}}
\newcommand{\ex}[1]{\left\langle #1\right\rangle}
\renewcommand{\vec}[1]{\boldsymbol{#1}}
\newcommand{\Bth}{\boldsymbol{\theta}}
\newcommand{\Cov}{\Gamma}
\newcommand{\vecaop}{\hat{\boldsymbol a}}

\newsavebox{\scenariotablebox}

\crefname{equation}{Eq.}{Eqs.}
\crefname{section}{Sec.}{Secs.}
\crefname{appendix}{Appendix}{Appendices}
\crefname{subsection}{Sec.}{Secs.}
\crefname{subsubsection}{Sec.}{Secs.}
\crefname{subappendix}{Appendix}{Appendices}
\crefname{figure}{Fig.}{Figs.}
\crefname{table}{Table}{Tables}
\Crefname{equation}{Equation}{Equations}
\Crefname{section}{Section}{Sections}
\Crefname{subsection}{Section}{Sections}
\Crefname{subsubsection}{Section}{Sections}
\Crefname{appendix}{Appendix}{Appendices}
\Crefname{subappendix}{Appendix}{Appendices}
\Crefname{figure}{Figure}{Figures}
\Crefname{table}{Table}{Tables}

\begin{document}

\title{From classical scattering data to\\Heisenberg-scaling multiparameter sensing}

\author{Maximilian Weimar,\authormark{1,$\dag$} Shuheng Liu,\authormark{2,3,$\dag$,*} Jakob Hüpfl,\authormark{1} Qiongyi He, \authormark{2,4} Stefan Rotter,\authormark{1}  and Giuseppe Vitagliano\authormark{3,5}}
\address{\authormark{1}Institute for Theoretical Physics, TU Wien, A-1040 Vienna, Austria\\
\authormark{2} State Key Laboratory of Artificial Microstructure and Mesoscopic Physics, School of Physics, Frontiers Science Center for Nano-optoelectronics, $\&$ Collaborative Innovation Center of Quantum Matter, Peking University, Beijing 100871, China \\ 
\authormark{3}Vienna Center for Quantum Science and Technology, Atominstitut, TU Wien,
A-1020 Vienna, Austria \\
\authormark{4} Collaborative Innovation Center of Extreme Optics, Shanxi University, Taiyuan, Shanxi 030006, China \\
\authormark{5}Instituto de F\'isica Corpuscular, Universitat de Val\'encia -- Consejo Superior de Investigaciones Cient\'ificas, Parc Cient\'ific, E-46980 Paterna, Valencia, Spain }
\authormark{$\dag$} The authors contributed equally to
this work.\\
\email{\authormark{*}liushuheng@pku.edu.cn}

\begin{abstract}Wavefront shaping and quantum light can improve the precision with which target properties are inferred from scattered fields, even in complex media. Yet many sensing tasks require several properties of the same target to be estimated at once. For light-sensitive samples, this calls for optimal multiparameter scattering protocols that operate within a limited photon budget. For passive, lossless scattering with full channel access, we show how a classical calibration of the scattering matrix and its parameter derivatives specifies a complete squeezed-light protocol, from probe wavefronts to homodyne readout. We apply this approach to localization, orientation, and shape estimation in an 80-channel waveguide, considering both clean and disordered configurations. In all four tasks, suitably designed probes achieve simultaneous Heisenberg scaling with the minimum number of squeezed wavefronts allowed by the parameter count. Optimized homodyne detection attains the quantum bound to numerical precision using a number of detected modes independent of the total channel count. For probes with simultaneous Heisenberg scaling, the gain over optimal classical illumination grows linearly with the mean photon number.
\end{abstract}

\section{Introduction}

Spatially structured light is a versatile tool for sensing and imaging~\cite{Forbes2021Structured}: wavefront shaping makes it possible to control light even in complex scattering media~\cite{VellekoopMosk2007,Mosk2012Controlling,RotterGigan2017,Cao2022Shaping,Popoff2010TransmissionMatrix,Gigan2022Roadmap,goel2024inverse} and to tailor the illumination to a target embedded in them~\cite{Ambichl2017GWS,Horodynski2020,bouchet2021maximum}, while quantum light can further enhance the estimation precision~\cite{Moreau2019QuantumImaging,LibBromberg2022,Defienne2024Advances}.
However, optical measurements on fragile samples are limited by the number of photons that the sample can tolerate~\cite{Taylor2013}. Within such a dose, one often wants to determine several properties of the same target, such as its position, orientation, and shape, from the same scattered light. Three ingredients then set the precision: (i) the spatial structure of the illumination, which determines how strongly the scattered field responds to each parameter; (ii) the spatial structure of the readout, which determines how much of this response is captured; and (iii) the quantum fluctuations of the light, which determine how well the captured response can be resolved~\cite{Moreau2019QuantumImaging,BrambilaSorelli2026,fadel2024quantummetrologycontinuousvariable}.

Each of these ingredients has been studied, but mostly in isolation or for a single parameter. For coherent light, the scattering matrix and its parameter derivatives yield the most informative wavefronts for a single parameter, even in strongly scattering media~\cite{bouchet2021maximum,BouchetCarminatiMosk2020} – a protocol which has recently also been extended to the multiparameter case~\cite{VerreusselSeifertMosk2026}. On the detection side, measuring the light in suitably chosen modes can extract far more information than direct intensity detection, as in the resolution of two incoherent point sources below the Rayleigh limit~\cite{TsangNairLu2016,LupoHuangKok2020,Zanforlin2022}. For single-parameter estimation, homodyne detection with suitable phases attains the quantum limit of coherent probes~\cite{bouchet2021maximum}. Moreover, recent studies revealed the mechanism for the production of parameter-relevant information as a scattering object is probed by coherent light and how the information propagates through space until it is captured by detectors \cite{huepfl2024continuity,weimar2026controlling}. Going beyond coherent light, it has been shown that squeezed light can enhance the estimation precision of a single parameter~\cite{caves_1981,Xiao1987Precision,Grangier1987Squeezed,ligo2011gravitational,Taylor2013,schnabel2017squeezed} – an observation that has later been extended to the multiparameter case as well~\cite{GenonietalPRA2013,Gagatsos2016Gaussian,gessnerNatComm20}. More broadly, for a single parameter, the optimal Gaussian strategy in a passive multimode network is essentially one squeezed vacuum read out by homodyne detection~\cite{Matsubara2019,Monras2006Optimal,GAIBA2009934}, even though the theoretical optimal measurement can be more complex and often inaccessible~\cite{monras2013phase,Safranek_2018,Nichols_2018,Oh2019}. For intense multimode Gaussian light the squeezing is best placed in the mode that carries the parameter information~\cite{PinelPRA2012} and Heisenberg scaling can be reached with a single squeezer and homodyne detection in a suitable passive network~\cite{Gramegna2021}. The scattering description identifies the optimal squeezed wavefront in complex media~\cite{rachbauer2024find}, with quantum correlations of light surviving multiple scattering and being restored or manipulated through wavefrontshaping~\cite{Smolka2009,valencia2020unscrambling,LibBromberg2022}. Beyond single parameters, multimode squeezing has improved two-dimensional beam positioning beyond the shot-noise limit~\cite{Treps2003,Pooser2015Ultrasensitive,Li2022HigherOrder,Zhang2025BeamTracking}, and has been shown to allow simultaneous Heisenberg scaling in various sensing problems, e.g., positioning~\cite{Reichert2024} and multiparameter interferometry~\cite{Rai2025TwoParameters,Rai2025ThreeParameters,RaiFacchiTammaTwoPort2026}. In the multiparameter case, however, the situation is significantly more complex, as measurements that are optimal for individual parameters may be incompatible~\cite{Ragy_2016,szczykulska2016multi,liu2020quantum,ALBARELLI2020126311,Demkowicz_Dobrza_ski_2020}. General precision and compatibility bounds have been studied extensively~\cite{holevo2011probabilistic,Matsumoto_2002,Ragy_2016,Carollo2019,AlbarelliFrielDatta2019,Sidhuetal2021}, including for specified multimode probes~\cite{sorelli2023gaussian,Boeschoten2025MultiParameterModeEstimation}.

What remains missing is a method that converts a given sample’s scattering response into a complete joint sensing protocol, specifying the probe wavefronts, photon allocation, and measurement. Optimizing wavefronts separately for individual parameters can leave some parameter combinations with only standard-quantum-limit scaling. Furthermore, measurements optimal for individual parameters may be incompatible, so a joint protocol must also establish how closely its readout can approach the quantum precision bound. In multiphase interferometry, probes designed jointly for all parameters can outperform strategies that estimate them separately
~\cite{HumphreysMultiphasePRL,pezzeetalPRL2017multi,Lib2026Qutrit}, but there the parameters act as phase shifts on known modes. From a mathematical point of view, a recent general observation has been made that the number of squeezed modes limits how many parameter combinations can be enhanced to the Heisenberg scaling~\cite{RaiFacchiTamma2026}.
This general result, however, does not yet establish whether in a concrete and complex scattering scenario a given sample would admit wavefronts that realize this, and if so, how to distribute a fixed photon budget among them, which measurement extracts the information jointly, or how the result compares with the best classical illumination of the same sample.

Here, we address precisely these questions, trying to explore a variety of problems that allow us to draw broader conclusions on the simultaneous achievability of Heisenberg scaling for multiple parameters in a complex scattering problem.
In a nutshell, we develop a numerical optimization that allows us to extract a full multiparameter sensing protocol from the provided scattering matrix. No matter how complex it is, we show that only a small number of key modes (related to the parameters to be estimated) have to be populated (with squeezed light) to achieve simultaneous Heisenberg scaling, and also that this scaling can be saturated via homodyne measurement preceded by an appropriate linear optics circuit, directly obtained from the scattering matrix as an output of our optimization.

Specifically, we apply this construction to localization, orientation, and shape estimation in an $80$-channel waveguide (with and without disorder) and ask three questions: How much can a few squeezed wavefronts lower the summed-variance bound relative to optimal classical illumination at about one photon per repetition (\cref{subsec:FixedBudgetResults})? Under what conditions do the precision bounds exhibit Heisenberg scaling for all parameters simultaneously (\cref{subsec:PhotonScaling})? How closely can homodyne detection approach the quantum precision bound, and how many detected modes are required (\cref{subsec:OptimalMeasurements})?

We show that, for passive lossless scattering with full channel access, the scattering matrix together with its first parameter derivatives, computed or measured interferometrically at a reference configuration~\cite{Popoff2010TransmissionMatrix,RotterGigan2017}, fix the complete sensing protocol. Projecting the quantum Wigner--Smith generators onto $K$ candidate squeezed wavefronts yields $K\times K$ response matrices, one for each of the $p$ parameters, that decide which parameter combinations reach Heisenberg scaling and guide the choice of wavefronts and photon allocation. The same matrices give a closed-form homodyne setting on the $K$ squeezed outputs that captures all of the Heisenberg-scaling information, and they identify at most $pK$ further modes that, in all tasks studied here, closely approach the quantum bound at finite budgets, independently of the number of channels.

\section{Methods}
\label{sec:Methods}

\subsection{Setting and scattering description}
\label{subsec:Setting}

\begin{figure}[!htbp]
\centering
\includegraphics[width=\textwidth]{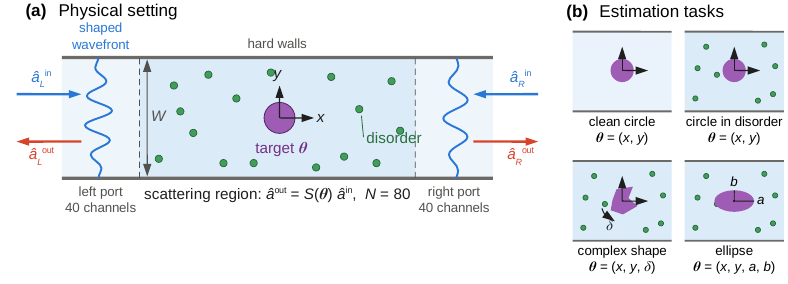}
\caption[Setting and estimation tasks.]{Setting and estimation tasks. (a)~Top view of the two-port waveguide of width $W$ with hard walls. Shaped wavefronts (blue) enter through the left and right ports, and the scattered light (red) leaves through both ports. The target (purple), with parameters $\Bth$, and randomly placed background scatterers (green) determine the scattering matrix $S(\Bth)$ between the $N=80$ channels, $40$ per port (\cref{subsec:Setting}). Here $x$ points along the waveguide axis and $y$ across it. (b)~The four estimation tasks studied in \cref{sec:Results}. Target outlines are schematic. The preparation and the measurement of the light are shown in \cref{fig:protocol}.}
\label{fig:fig1}
\end{figure}

The situation we consider is sketched in \cref{fig:fig1}(a): A target is embedded in a quasi-two-dimensional multimode waveguide, possibly among randomly placed background scatterers. Monochromatic, spatially structured light is injected through the ports at both ends of the waveguide, and the scattered light leaving through both ports is measured in both amplitude and phase. The unknown properties of the target, such as its position, orientation, or shape, form the parameter vector $\Bth=(\theta_1,\ldots,\theta_p)$. We consider local estimation: the parameters are known to lie close to an operating point $\Bth_0$, for instance from previous measurements, and the task is to estimate their small deviations from $\Bth_0$ as precisely as possible, for a fixed mean number of photons sent into the medium.

In our examples, each port supports $40$ propagating channels, and, as in previous studies of optimal wavefront shaping~\cite{Ambichl2017GWS,bouchet2021maximum,RotterGigan2017}, we assume control over all $N=80$ channels (partial access is discussed in \cref{sec:Conclusion}). We study four tasks [\cref{fig:fig1}(b)]: The first two concern the position $\Bth=(x,y)$ of a circular target, placed either on the axis of an otherwise empty (clean) waveguide or among background scatterers (disorder). The other two concern targets in disorder, namely the position and orientation of a complex-shaped target, $\Bth=(x,y,\delta)$, and the position and semi-axes of an elliptical target, $\Bth=(x,y,a,b)$. The numerical model is described in Appendix~\ref{sec:NumericalMethods}.

The scattering matrix $S(\Bth)$ maps the complex amplitudes $\boldsymbol\alpha^{\rm in}$ of the incident field in the $N$ channels onto those of the outgoing field, $\boldsymbol\alpha^{\rm out}=S(\Bth) \boldsymbol\alpha^{\rm in}$. It contains the full complexity of the medium, can be computed numerically or measured interferometrically~\cite{Popoff2010TransmissionMatrix,RotterGigan2017}, and is unitary for flux-normalized amplitudes in the absence of absorption. A small parameter change alters the outgoing field as
\bea
\partial_\mu\boldsymbol\alpha^{\rm out}&=i S Q_\mu \boldsymbol\alpha^{\rm in},\\
Q_\mu&=-iS^\dagger\partial_\mu S,
\label{eq:GWSOperator}
\eea
where $\partial_\mu=\partial/\partial\theta_\mu$ and the Hermitian matrix $Q_\mu$ is the generalized Wigner--Smith (GWS) operator of $\theta_\mu$~\cite{Ambichl2017GWS,Horodynski2020}. For $\theta$ being the angular frequency it reduces to the Wigner--Smith time-delay matrix~\cite{Wigner1955,Smith1960}. Because $\|\partial_\mu\boldsymbol\alpha^{\rm out}\|=\|Q_\mu\boldsymbol\alpha^{\rm in}\|$, the GWS operator measures, directly in the space of incident wavefronts, how strongly the outgoing field responds to a change of $\theta_\mu$. At the operating point, $S^\dagger(\Bth_0)S(\Bth_0+\mathrm d\Bth)=\id+i\sum_\mu Q_\mu\,\mathrm d\theta_\mu+\mathcal O(\|\mathrm d\Bth\|^2)$, so $Q_\mu$ is the local generator of translations in $\theta_\mu$ in the input-mode basis~\cite{Ambichl2017GWS,rachbauer2024find}. Its eigenvectors, the GWS eigenchannels, are incident wavefronts whose outgoing field only acquires a global phase under a small parameter change, at a rate given by the corresponding eigenvalue.

\subsection{Quantum Wigner--Smith operators and precision limits}
\label{subsec:QFIM}

For quantum light, each channel is treated as a bosonic mode with annihilation operator $\hat a_i$, and we collect these operators in the vector $\vecaop$. Lossless linear scattering transforms them like the classical amplitudes, $\vecaop\to S(\Bth)\vecaop$, which corresponds to a unitary transformation of the quantum state of the light, $\ket{\Psi(\Bth)}=\hat U(\Bth)\ket{\Psi_{\rm in}}$. The change of this state with the parameters is generated by the QWS operators $\hat Q_\mu$~\cite{rachbauer2024find},
\be
\hat Q_\mu=-i\hat U^\dagger(\Bth) \partial_\mu\hat U(\Bth),
\qquad
\partial_\mu\ket{\Psi(\Bth)}=i \hat U(\Bth) \hat Q_\mu\ket{\Psi_{\rm in}}.
\label{eq:QWSGenerator}
\ee
The QWS operators are the Fock-space counterparts of the GWS matrices and have the form of the local Hermitian generators used in quantum metrology~\cite{Boixo2007Generalized,PangJordan2017,rachbauer2024find}.
They follow from the classical GWS matrices by replacing the field amplitudes $\alpha_i$ and $\alpha_i^\ast$ in the quadratic form $\boldsymbol\alpha^\dagger Q_\mu\boldsymbol\alpha$ with the mode operators $\hat a_i$ and $\hat a_i^\dagger$ \cite{rachbauer2024find} (Appendix~\ref{sec:AppendixQWS},\cite{rachbauer2024find}),
\be
\hat Q_\mu=\sum_{i,j=1}^{N}(Q_\mu)_{ij} \hat a_i^\dagger\hat a_j .
\label{eq:SecondQuantizedQWS}
\ee

To quantify the precision of the estimation we consider (as is common) the covariance matrix $\mathbf\Sigma$ of any locally unbiased estimator, that is, one that is unbiased to first order around $\Bth_0$. After $M$ i.i.d. repetitions of the sensing protocol, such a covariance matrix is bounded as~\cite{Helstrom1976,holevo2011probabilistic,BraunsteinCaves1994,parisMetrev09,liu2020quantum}
\be
\mathbf\Sigma\geq\frac{1}{M}\left(\mathcal F^Q\right)^{-1},
\label{eq:QCRB}
\ee
which is the multiparameter quantum Cram\'er--Rao bound (QCRB), where $\mathcal F^Q$ is the quantum Fisher information matrix (QFIM). For pure probes, the QFIM equals four times the symmetrized covariance matrix of the QWS generators in the incident light (Appendix~\ref{sec:AppendixQWS},\cite{rachbauer2024find}),
\be
\mathcal F^Q_{\mu\nu}=2\ex{\{\Delta\hat Q_\mu,\Delta\hat Q_\nu\}}_{\rm in},
\label{eq:QFIMMetric}
\ee
with $\Delta\hat Q_\mu=\hat Q_\mu-\ex{\hat Q_\mu}_{\rm in}$. A probe is thus informative when the generators fluctuate strongly.

The diagonal entries of the inverse QFIM give the individual variance bounds when the parameters, which we consider in dimensionless coordinates scaled by the waveguide width $W$, are estimated jointly.
For the numerical tasks these are $x/W$, $y/W$, $a/W$, $b/W$, and $\delta/(1\,\mathrm{rad})$, and we consider an A-optimal objective, that is, the trace of the inverse QFIM, which in turn bounds the sum of the variances of the parameters in these coordinates~\cite{meyer2021variational,VerreusselSeifertMosk2026},
\begin{equation}
C=\Tr\left[\left(\mathcal F^Q\right)^{-1}\right].
\label{eq:TraceQCRB}
\end{equation}
From \cref{eq:QCRB} we thus get that, after $M$ repetitions, the summed variance is bounded below by $C/M$. 
We compare probes at the same mean number of incident photons per repetition, $\bar n$, and the classical benchmark scales as $1/\bar n$ in variance, the standard quantum limit (SQL), while full-rank Heisenberg scaling gives a variance bound proportional to $1/\bar n^2$~\cite{giovannetti2004quantum,giovannetti2006quantum,pezzerev18}.

Unlike for a single parameter~\cite{BraunsteinCaves1994,parisMetrev09}, the QCRB cannot always be reached for several parameters, because the measurements that are optimal for the individual parameters may be incompatible~\cite{szczykulska2016multi,Ragy_2016,liu2020quantum,Demkowicz_Dobrza_ski_2020}. For pure probes, it can be reached in the limit of many repetitions if and only if the Berry curvature, a quantity known from the theory of geometric phases~\cite{Berry1984Quantal,Bohm2003Geometric},
\be
\Omega^{\rm B}_{\mu\nu}=-i\ex{[\hat Q_\mu,\hat Q_\nu]}_{\rm in}
\label{eq:BerryQWS}
\ee
vanishes for all pairs of parameters~\cite{Matsumoto_2002,Ragy_2016}. Since the commutator of two quadratic generators like those of \cref{eq:SecondQuantizedQWS} is again quadratic, the Berry curvature depends only on the first-order coherence $\ex{\hat a_i^\dagger\hat a_j}_{\rm in}$ of the probe and grows at most linearly with $\bar n$, whereas the QFIM of squeezed probes can grow quadratically (Appendix~\ref{sec:AppendixQWS}). For probes with Heisenberg scaling, incompatibility therefore generically fades.

\subsection{Squeezed-light probes, classical benchmark, and homodyne readout}
\label{subsec:ProbeFamilies}

\Cref{eq:QFIMMetric} applies to any pure probe, but not every probe is practical: states with strong photon-number fluctuations, such as a superposition of the vacuum with a highly excited Fock state, can make the QFI arbitrarily large at a fixed mean photon number~\cite{Hyllus2010Entanglement,pezzerev18,rivas2010precision,Zhang2013UnboundedQFI}. However, such states promise a large QFI only on paper: their information stems from rare events and is accessible only after an impractically large number of repetitions~\cite{Tsang2012ZivZakai,GiovannettiMaccone2012SubHeisenberg,HallWiseman2012Nonlinear}, and they are extremely difficult to prepare. We therefore restrict ourselves to Gaussian probes and measurements, which can be built from standard components such as squeezed-light sources, passive linear networks, and homodyne detectors~\cite{Weedbrook2012,schnabel2017squeezed,fadel2024quantummetrologycontinuousvariable}, and in which the field quadratures have Gaussian statistics~\cite{BraunsteinvanLoock2005,Adesso2014Continuous,Serafini2017Quantum}. Their QFI grows at most quadratically with $\bar n$ and follows from simple matrix algebra (Appendix~\ref{sec:GaussianParametrization}). We also consider only Gaussian measurements, i.e., homodyne detection after a generic multimode linear optical unitary. Since the scattering is also modeled by a Gaussian unitary state transformation, we thus consider a fully Gaussian framework, which is practical for implementations overall.

\begin{figure}[!htbp]
\centering
\includegraphics[width=\textwidth]{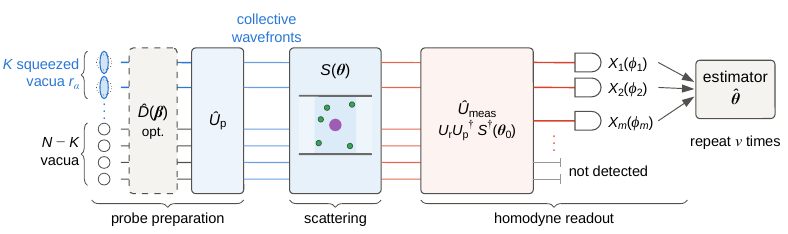}
\caption[Protocol.]{Protocol as a mode circuit. $K$ single-mode squeezed vacua (noise ellipses) and $N-K$ vacuum modes (circles) are optionally displaced by $\hat D(\boldsymbol\beta)$ and mapped by a passive network $\hat U_{\rm p}$ onto collective wavefronts in the $N$ incident channels of both ports (\cref{subsec:ProbeFamilies}). After scattering, the readout network $\hat U_{\rm meas}$ undoes the known transformation of the operating point and routes $m$ informative modes to homodyne detectors with local-oscillator phases $\phi_j$, while the remaining modes are not detected (\cref{subsec:ProbeFamilies} and \cref{fig:homodyne}). The procedure is repeated $M$ times and the records are processed into the estimate $\hat\Bth$.}
\label{fig:protocol}
\end{figure}

Concretely, we first consider pure Gaussian probes with zero mean field, which can be prepared from single-mode squeezed vacua followed by a passive linear network (Appendix \ref{sec:GaussianParametrization}). We also investigate probes with a coherent displacement. For the four tasks considered in \cref{fig:fig1}(b) (localization, orientation, and shape estimation), our best-found probes at the reference photon budget do, however, always have zero displacement (\cref{subsec:FixedBudgetResults}). In the protocol shown in \cref{fig:protocol}, a passive linear network $\hat U_{\rm p}$, described by an $N\times K$ wavefront matrix $V$, maps $K$ squeezed vacuum modes and $N-K$ vacuum modes onto the incident channels,
\be
\ket{\psi(V,\vec r)}=\hat U_{\rm p}(V)\left[\prod_{\alpha=1}^{K}\hat S_\alpha(r_\alpha)\right]\ket{\mathbf 0},
\label{eq:FixedKGaussianProbe}
\ee
where $\hat S_\alpha(r_\alpha)=\exp[\tfrac{r_\alpha}{2}(\hat a_\alpha^2-\hat a_\alpha^{\dagger 2})]$ is the single-mode squeezing operator (not to be confused with the scattering matrix $S$), which
reduces the noise variance of one quadrature, $q_\alpha$, by the factor $e^{-2r_\alpha}$ and increases that of the conjugate quadrature, $p_\alpha$, by $e^{2r_\alpha}$. 
This turns the circular noise distribution of the vacuum into an ellipse. The network sends the squeezed mode $\alpha$ into a collective wavefront $v_\alpha$, a normalized superposition of the incident channels of both ports, just like an optimized wavefront in classical wavefront shaping,
\begin{equation}
\hat U_{\rm p}(V)\,\hat a_\alpha^\dagger\,\hat U_{\rm p}^\dagger(V)=\sum_{i=1}^{N}V_{i\alpha}\hat a_i^\dagger ,
\qquad
V^\dagger V=\id_K ,
\label{eq:Wavefront}
\end{equation}
where $\hat a_i^\dagger$ creates a photon in the incident channel $i$ and the wavefront $v_\alpha$ is the $\alpha$-th column of $V$. The matrix $V$ thus contains the first $K$ columns of the $N\times N$ unitary matrix $U_{\rm p}$ of the network, whose remaining columns act on vacuum and do not affect the probe (Appendix~\ref{sec:GaussianParametrization}).
A squeezed vacuum contains on average $\sinh^2r_\alpha$ photons, which thus makes the photon budget $\bar n=\sum_\alpha\sinh^2r_\alpha$. 
Here $K$ is thus the squeezing rank, which counts squeezers rather than illuminated channels. 
Since the mean field of these probes vanishes, we call them zero-displacement probes. Displaced probes, which also carry a coherent amplitude, are described in Appendix~\ref{sec:GaussianParametrization}.

The classical reference is the optimal coherent wavefront. For coherent light with incident amplitude vector $\boldsymbol\alpha$, the QFIM simply measures how strongly the outgoing field changes [\cref{eq:GWSOperator}, Appendix~\ref{sec:AppendixQWS}], and the best coherent cost is
\begin{align}
\mathcal F^{Q,{\rm coh}}_{\mu\nu}[\boldsymbol\alpha]
&=4 \mathrm{Re}\left[(\partial_\mu\boldsymbol\alpha^{\rm out})^\dagger \partial_\nu\boldsymbol\alpha^{\rm out}\right]
=4 \mathrm{Re}\left[\boldsymbol\alpha^\dagger Q_\mu Q_\nu\boldsymbol\alpha\right],
\label{eq:CoherentQFIMGeneral}\\
C_{\rm coh}&=\min_{\boldsymbol\alpha^\dagger\boldsymbol\alpha=\bar n}\Tr\left[\left(\mathcal F^{Q,{\rm coh}}[\boldsymbol\alpha]\right)^{-1}\right] , 
\label{eq:CoherentReferenceCost}
\end{align}
which has also been considered in recent works~\cite{bouchet2021maximum,VerreusselSeifertMosk2026}. We certify that our numerical solutions are global optima and that $C_{\rm coh}$ also bounds every other classical state of light with the same $\bar n$, that is, every statistical mixture of coherent states, such as thermal or partially coherent light~\cite{Glauber1963,Sudarshan1963} (Appendix~\ref{sec:SuppCoherent}). Since the coherent QFIM grows linearly with the photon number, $C_{\rm coh}(\bar n)=C_{\rm coh}(1)/\bar n$ gives the SQL scaling, i.e., it corresponds to the usual classical benchmark. We thus quantify the advantage of squeezed light by the quantum gain $C_{\rm coh}/C$.

We do not impose compatibility when optimizing the probes, but we analyze the incompatibility of each optimized probe through the normalized index~\cite{Carollo2019,Tsang2020}
\begin{equation}
\eta=\left\|\left(\mathcal F^Q\right)^{-1/2}\Omega^{\rm B}\left(\mathcal F^Q\right)^{-1/2}\right\|_\infty ,
\label{eq:EtaIndex}
\end{equation}
where $\|\cdot\|_\infty$ is the spectral norm, i.e., the maximal singular value. This index vanishes if and only if the Berry curvature vanishes, and it confines the asymptotically attainable Holevo Cram\'er--Rao bound $C_{\rm H}$ to $C\leq C_{\rm H}\leq(1+2\eta)C$ (Appendix~\ref{sec:SuppCompatibility}).

\begin{figure}[!htbp]
\centering
\includegraphics[width=\textwidth]{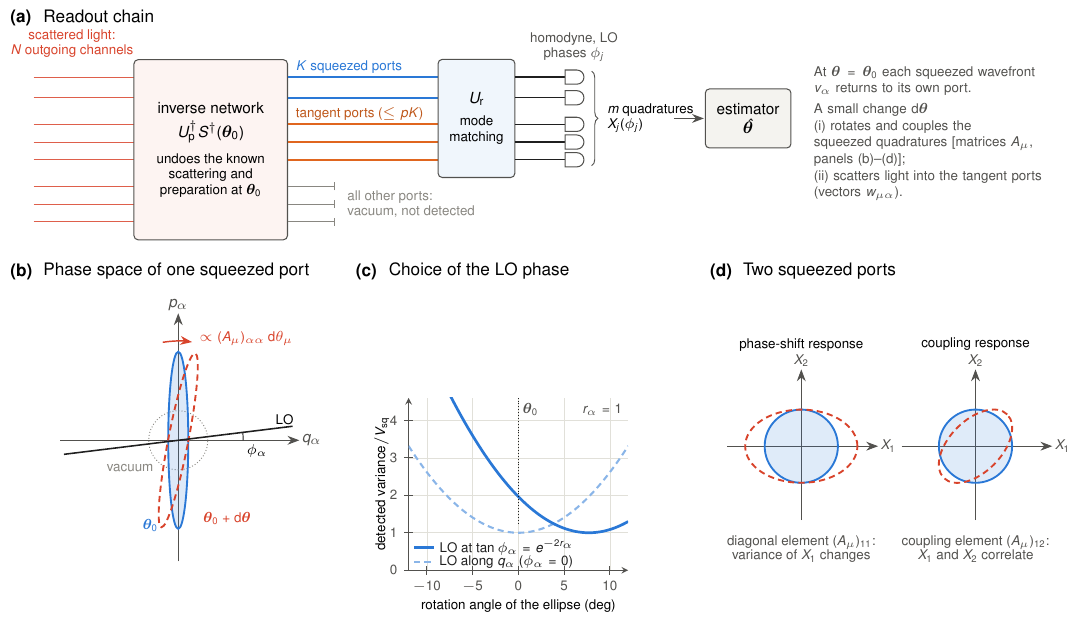}
\caption[Homodyne readout.]{Homodyne readout. (a)~The inverse network $U_{\rm p}^\dagger S^\dagger(\Bth_0)$ undoes the known scattering and preparation at the operating point, so that each squeezed wavefront returns to its own detector port. A small parameter change rotates and mixes the squeezed quadratures of these $K$ ports and scatters light into at most $pK$ tangent ports, while all other ports remain in vacuum to first order and are not detected. A mode-matching network $U_{\rm r}$ and $m$ homodyne detectors with LO phases $\phi_j$ complete the setting [\cref{eq:MeasurementNetwork}]. (b)~Phase space of one squeezed port. At $\Bth_0$ the Wigner function, a phase-space picture of the quadrature noise, is squeezed along $q_\alpha$ (blue), and a parameter change rotates it by an angle proportional to $(A_\mu)_{\alpha\alpha}\mathrm d\theta_\mu$ (red, exaggerated). The LO is tilted by $\phi_\alpha$ from the squeezed axis. (c)~Detected variance, in units of the squeezed variance $V_{\rm sq}=e^{-2r_\alpha}/2$, versus the rotation angle for $r_\alpha=1$, with the LO along the squeezed quadrature (dashed, insensitive to first order at $\Bth_0$) and tilted according to \cref{eq:PhaseLaw} (solid). (d)~Joint statistics of two homodyne records, scaled to unit variance at $\Bth_0$ (blue circles). A diagonal element of $A_\mu$ changes the variance of one record (left), whereas an off-diagonal element correlates the two records (right). For the clean-circle probe of \cref{fig:anatomy}, $x$ acts only through the first mechanism and $y$ only through the second.}
\label{fig:homodyne}
\end{figure}

In a next step, we analyze how closely we can approach the ideal QCRB with a Gaussian measurement. Specifically, we consider a passive network that acts on the outgoing channels, and $m$ of its output modes are measured by homodyne detection, each with a strong local oscillator (LO) whose phase $\phi_j$ selects the detected quadrature (\cref{fig:protocol}). For zero-displacement probes, the information lies in the noise of the homodyne records, whose classical Fisher information matrix $\mathcal F^{\rm C}$ sets the attainable precision as $\mathbf\Sigma \simeq (M\mathcal F^{\rm C})^{-1}$ (valid for a large number of repetitions $M\gg 1$) (Appendix~\ref{sec:SuppMeasurement}). We design the measurement network in two steps,
\be
U_{\rm meas}=U_{\rm r} U_{\rm p}^\dagger S^\dagger(\Bth_0).
\label{eq:MeasurementNetwork}
\ee
The first step undoes the known scattering and preparation, so that each squeezed wavefront returns to its own detector port, while all other ports carry vacuum [\cref{fig:homodyne}(a)]. A small parameter change then alters the noise of these $K$ ports and scatters light into at most $pK$ initially empty ports, which we call tangent ports and which the mode-matching network $U_{\rm r}$ mixes with the squeezed ports before detection. In this tangent-space readout, the number of detected modes, $m\leq K(p+1)$, does not depend on the number of channels.

\section{Results}
\label{sec:Results}

We now apply the method of \cref{sec:Methods} to the four tasks of \cref{fig:fig1}(b). For each task, we proceed in three steps, which answer, in turn, the three questions raised in the introduction. First, at a fixed photon budget, we minimize the cost $C$ of \cref{eq:TraceQCRB} over the squeezed wavefronts, the squeezing parameters, and, for displaced probes, the displacement, and we compare the result with the certified coherent benchmark $C_{\rm coh}$ of \cref{eq:CoherentReferenceCost} (\cref{subsec:FixedBudgetResults}). Since this problem is not convex, we report the best values found from many initial states (Appendix~\ref{sec:SuppProtocol}). We increase the number $K$ of squeezed wavefronts step by step and report, for each task, the smallest $K$ whose cost lies within $1\%$ of the lowest cost found, which we call the operational rank $K_{\rm rep}$. Second, we determine how the quantum gain scales with the photon number when the shape of a probe is held fixed, and we construct probes with Heisenberg scaling in all parameters (\cref{subsec:PhotonScaling}). Third, for each fixed probe, we optimize the mode-matching network $U_{\rm r}$ and the LO phases of the homodyne readout of \cref{eq:MeasurementNetwork} by minimizing $\Tr[(\mathcal F^{\rm C})^{-1}]$, which can never be smaller than $C$ (\cref{subsec:OptimalMeasurements}). Finally, \cref{subsec:TakeHome} summarizes the general lessons.

Unless stated otherwise, all comparisons use the budget $\bar n_0=\sinh^2(1)\simeq1.381$ of a single squeezed vacuum with $r=1$, which corresponds to $8.7$~dB of squeezing. For continuous-wave sources, one repetition corresponds to one temporal mode, whose duration is set by the inverse detection bandwidth, so that $\bar n$ is the mean photon number per temporal mode and the total dose is $M\bar n$.

\subsection{Squeezed wavefronts versus optimal classical wavefront shaping}
\label{subsec:FixedBudgetResults}

\begin{table}[!htbp]
\centering
\caption{Summary of the four $80$-channel tasks at the reference budget $\bar n_0=\sinh^2(1)$. $C_{\rm coh}$ is the certified optimal coherent cost, which also bounds all classical probes (\cref{subsec:ProbeFamilies}). $C_{\rm sq}$ is the best-found cost of the zero-displacement squeezed family (\cref{subsec:ProbeFamilies}) at the operational rank $K_{\rm rep}$ (\cref{sec:Results}), and the gain is $C_{\rm coh}/C_{\rm sq}$. The rank of the leading coefficient $\mathcal F^{(2)}$ of \cref{eq:LeadingQFIM} decides whether the selected probe has Heisenberg scaling in all parameters (full rank $p$), and $\eta$ is the incompatibility index of \cref{eq:EtaIndex}. The last two columns give the ratio $\Tr[(\mathcal F^{\rm C})^{-1}]/C_{\rm sq}$ of the homodyne cost to the quantum cost for the closed-form setting of \cref{eq:PhaseLaw} on the $K_{\rm rep}$ squeezed ports and for the optimized tangent-space readout of $m$ modes (\cref{subsec:OptimalMeasurements}). A dash marks a singular Fisher matrix. Costs use the dimensionless coordinates defined in \cref{subsec:QFIM}.}
\label{tab:ScenarioComparison}
\footnotesize
\setlength{\tabcolsep}{3pt}%
\sbox{\scenariotablebox}{%
\begin{tabular}{llcccccccc}
\toprule
Task & $\Bth$ & $C_{\rm coh}$ & $C_{\rm sq}$ & Gain & $K_{\rm rep}$ & \shortstack{rank\\$\mathcal F^{(2)}$} & $\eta$ & \shortstack{Closed\\form} & \shortstack{Optimized\\($m$)} \\
\midrule
Clean circle & $(x,y)$ & $8.6400{\times}10^{-6}$ & $3.3956{\times}10^{-6}$ & $2.54$ & $2$ & $2$ & $3{\times}10^{-11}$ & $1.0366$ & $1.0000$ ($6$) \\
Circle in disorder & $(x,y)$ & $1.6828{\times}10^{-5}$ & $5.4086{\times}10^{-6}$ & $3.11$ & $2$ & $2$ & $2{\times}10^{-9}$ & $1.0105$ & $1.0000$ ($6$) \\
Complex shape & $(x,y,\delta)$ & $5.5028{\times}10^{-3}$ & $1.2632{\times}10^{-3}$ & $4.36$ & $1$ & $1$ & $2{\times}10^{-7}$ & -- & $1.0000$ ($4$) \\
Ellipse & $(x,y,a,b)$ & $6.6855{\times}10^{-5}$ & $2.8814{\times}10^{-5}$ & $2.32$ & $3$ & $4$ & $5{\times}10^{-9}$ & $1.1050$ & $1.0000$ ($15$) \\
\bottomrule
\end{tabular}}%
\ifdim\wd\scenariotablebox>\linewidth
\resizebox{\linewidth}{!}{\usebox{\scenariotablebox}}%
\else
\usebox{\scenariotablebox}%
\fi
\end{table}

At $\bar n_0\simeq 1.38$ mean incident photons per repetition, the selected squeezed probes lower the bound on the summed variance by factors of $2.32$--$4.36$ at the same photon budget and number of repetitions (\cref{tab:ScenarioComparison}). 
These are joint-estimation bounds, while the coherent reference lower-bounds the cost of any classical probe in the stated model. In our schemes, the optimized homodyne readouts attain the squeezed bounds to the reported numerical precision.

The gain is carried by very few squeezed wavefronts, as shown by the ranks $K_{\rm rep}$ in \cref{tab:ScenarioComparison}, even though each optimized wavefront occupies many channels of both ports [\cref{fig:anatomy}(a,e)]. Allowing more squeezed wavefronts lowers the best-found cost by less than $1\%$ (Appendix~\ref{sec:SuppProtocol}), and only the ellipse task needs three. Adding a small coherent displacement does not help: searches seeded with small displacements return to zero displacement for all four selected probes, and for the ellipse a displacement can only partly replace a missing squeezed wavefront. Within the explored families, photons are thus better invested in squeezing than in a coherent amplitude. However, when there are too few squeezed wavefronts, displacement can add information along directions where the squeezed wavefronts alone provide little or none. 
With several parameters, a displacement can add rank to the quadratically growing information [\cref{eq:RankBound} and the discussion below it], which is why it can partly compensate for a missing squeezed wavefront in the task of estimating the properties of an ellipse.

The gain in the sum can be distributed unevenly among parameters. In the complex-shape task the orientation variance dominates for our choice of parameter scales, and the optimizer directs most of the sensitivity of its single squeezed wavefront toward orientation. The two circle examples show an advantage in both clean and disordered settings. Because the two circle tasks differ in target radius and position, the difference between their gains should not be read as an effect of disorder.

\subsection{Heisenberg scaling of all parameters}
\label{subsec:PhotonScaling}

Having investigated the gain of squeezing as compared to the best classical light strategy, we then ask if this gain persists as a {\it scaling} advantage. To find out when squeezing changes the scaling with the photon number, we fix the shape of a zero-displacement probe, that is, the wavefronts $V$ and the fractions $f_\alpha>0$ of the photon budget carried by the individual squeezed wavefronts, and increase the squeezing with the budget as
\be
\sinh^2r_\alpha(\bar n)=\bar n f_\alpha,
\qquad
\sum_{\alpha=1}^{K}f_\alpha=1.
\label{eq:ScalableAllocation}
\ee
The QFIM of such a probe can be computed exactly (Appendix~\ref{sec:SuppScaling}). At large $\bar n$, it is dominated by a term that grows quadratically,
\begin{align}
\mathcal F^Q(\bar n)&=\bar n^2\mathcal F^{(2)}+\bar n\mathcal F^{(1)}+\mathcal O(1),\nonumber\\
\mathcal F^{(2)}_{\mu\nu}&=8\sum_{\alpha,\beta=1}^{K}f_\alpha f_\beta(A_\mu)_{\alpha\beta}(A_\nu)_{\alpha\beta}=8\Tr(\tilde A_\mu\tilde A_\nu),
\label{eq:LeadingQFIM}
\end{align}
which depends only on the response matrices $A_\mu=\mathrm{Re}(V^\dagger Q_\mu V)$, i.e., the real parts of the GWS operators restricted to the squeezed wavefronts, weighted as $\tilde A_\mu=D_fA_\mu D_f$ with $D_f=\diag(\sqrt{f_1},\ldots,\sqrt{f_K})$. 
The diagonal elements $(A_\mu)_{\alpha\alpha}=v_\alpha^\dagger Q_\mu v_\alpha$ are the rates at which a change of $\theta_\mu$ shifts the phases of the squeezed wavefronts, and the off-diagonal elements describe how the change couples different squeezed wavefronts. Both effects rotate the squeezed quadratures toward the antisqueezed ones [\cref{fig:homodyne}(b)]. Since the antisqueezed noise is much stronger than the squeezed noise, even a small rotation changes the detected noise by a large relative amount, which is the mechanism of squeezed-light interferometry~\cite{caves_1981}. With a suitable detection phase, this relative change grows in proportion to $\bar n$, and the information, which depends on its square, therefore grows as $\bar n^2$.

Note also that the leading coefficient $\mathcal F^{(2)}$ does not depend on the budget, but is proportional to the matrix $\Tr(\tilde A_\mu\tilde A_\nu)$. If it has full rank, the bounds for all parameters, and for every fixed combination of them, decrease as $\bar n^{-2}$, and
\be
C(\bar n)=\frac{\Tr\left[(\mathcal F^{(2)})^{-1}\right]}{\bar n^{2}}+\mathcal O(\bar n^{-3}).
\label{eq:HeisenbergScaling}
\ee
If instead $\mathcal F^{(2)}$ is singular, the parameter combinations in its kernel gain information at most linearly in $\bar n$. For a fixed probe shape, Heisenberg scaling of all $p$ parameters therefore holds if and only if $\mathcal F^{(2)}$ has full rank, and the quantum gain $C_{\rm coh}/C$ then grows linearly with $\bar n$. 

This condition also sets a lower limit on the number of squeezed wavefronts. Real symmetric $K\times K$ matrices form a space of dimension $K(K+1)/2$, so at most $K(K+1)/2$ of the matrices $\tilde A_\mu$ can be linearly independent, and
\be
\operatorname{rank}\mathcal F^{(2)}\leq\min\left\{p,\;\frac{K(K+1)}{2}\right\}
\label{eq:RankBound}
\ee
for zero-displacement probes (cf.\ Ref.~\cite{RaiFacchiTamma2026}). Heisenberg scaling of $p$ parameters thus requires $K(K+1)/2\geq p$, which means at least two squeezed wavefronts for two or three parameters and at least three for four parameters. For planar localization, for instance, a single squeezed wavefront provides Heisenberg scaling for only one combination of the two coordinates. A coherent displacement carrying a fixed nonzero fraction of the total photon budget can raise the bound to $K(K+3)/2$ by adding at most one further direction of quadratic information per squeezed mode~\cite{RaiFacchiTamma2026}.

\begin{figure}[!htbp]
\centering
\includegraphics[width=\linewidth,height=0.77\textheight,keepaspectratio]{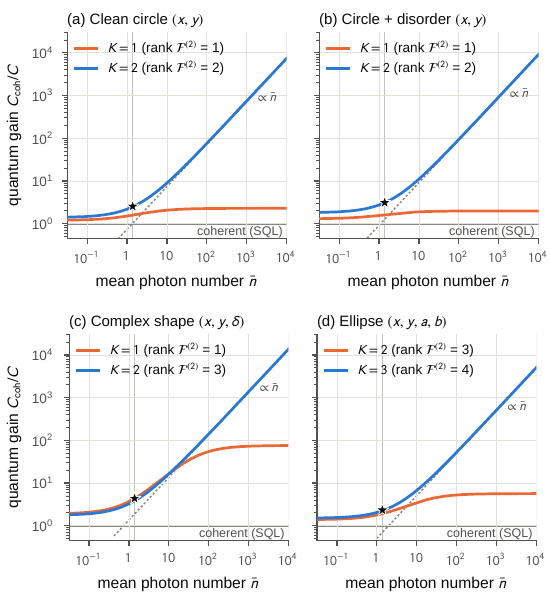}
\caption[Quantum gain versus photon number.]{Quantum gain $C_{\rm coh}/C$ over the certified coherent benchmark versus the mean photon number $\bar n$ for the four tasks, with the probe shape (wavefronts $V$ and photon fractions $f_\alpha$) held fixed as $\bar n$ varies [\cref{eq:ScalableAllocation}]. Blue: probes optimized for asymptotic scaling with the smallest number $K$ of squeezed wavefronts allowed by the rank bound, \cref{eq:RankBound} (\cref{tab:ScalableConstructions}). Orange: best-found probes at $\bar n_0$ with one squeezed wavefront fewer, whose leading coefficient $\mathcal F^{(2)}$ is rank deficient. Dotted: asymptote $\gamma\bar n$ (\cref{tab:ScalableConstructions}). Stars: probes selected at the reference budget $\bar n_0=\sinh^2(1)$ (vertical line), listed in \cref{tab:ScenarioComparison}. The horizontal line marks the coherent benchmark, which bounds every classical probe and scales as $1/\bar n$.}
\label{fig:gain}
\end{figure}

Whether a given probe reaches full rank depends on the scattering problem. To construct probes with Heisenberg scaling, we therefore minimize the leading-order cost of \cref{eq:HeisenbergScaling} directly,
\be
\underset{V, \vec f}{\text{minimize}}\quad \Tr\left[\mathcal F^{(2)}(V,\vec f)^{-1}\right],
\label{eq:AsymptoticOptimization}
\ee
over the wavefronts and the photon fractions. Both this cost and the rank of $\mathcal F^{(2)}$ are cheap to evaluate, because they involve only the small $K\times K$ matrices $A_\mu$. In all four tasks, the resulting probes reach full rank with exactly the minimum number of squeezed wavefronts allowed by \cref{eq:RankBound} (\cref{tab:ScalableConstructions}), and their quantum gain grows linearly with $\bar n$, whereas probes with one squeezed wavefront fewer allow for only a constant quantum gain (cf.~\cref{fig:gain}).

\begin{table}[!ht]
\centering
\caption{Zero-displacement probes optimized for asymptotic scaling, \cref{eq:AsymptoticOptimization}. $p$ is the number of parameters, $K$ the number of squeezed wavefronts, which equals the minimum allowed by \cref{eq:RankBound} in every task, and $f_\alpha$ their photon fractions. The leading coefficient has full rank $p$, so that $C\simeq c_{\rm H}/\bar n^2$ with $c_{\rm H}=\Tr[(\mathcal F^{(2)})^{-1}]$, in the dimensionless coordinates of \cref{subsec:QFIM}, and the quantum gain approaches $\gamma\bar n$ with $\gamma=C_{\rm coh}(1)/c_{\rm H}$.}
\label{tab:ScalableConstructions}
\footnotesize
\setlength{\tabcolsep}{3.0pt}
\begin{tabular}{lcccccc}
\toprule
Task & $p$ & $K$ & $f_\alpha$ & rank & $c_{\rm H}$ & $\gamma$ \\
\midrule
Clean circle & $2$ & $2$ & $0.74, 0.26$ & $2$ & $1.61{\times}10^{-5}$ & $0.74$ \\
Circle in disorder & $2$ & $2$ & $0.67, 0.33$ & $2$ & $2.53{\times}10^{-5}$ & $0.92$ \\
Complex shape & $3$ & $2$ & $0.89, 0.11$ & $3$ & $5.56{\times}10^{-3}$ & $1.37$ \\
Ellipse & $4$ & $3$ & $0.53, 0.32, 0.15$ & $4$ & $1.82{\times}10^{-4}$ & $0.51$ \\
\bottomrule
\end{tabular}
\end{table}

For three of the four tasks, the probe selected at $\bar n_0$ already has full rank (\cref{tab:ScenarioComparison}). The complex-shape task is the exception. At $\bar n_0$, it pays to concentrate all squeezing on the orientation in a single wavefront (\cref{subsec:FixedBudgetResults}), which by \cref{eq:RankBound} cannot provide Heisenberg scaling for three parameters. A second squeezed wavefront with a small fraction of the photons restores full rank and wins beyond about ten photons, by a margin that grows linearly with $\bar n$ (\cref{fig:gain}). Simultaneous Heisenberg scaling is thus not automatic, but has to be designed directly from the optimization in \cref{eq:AsymptoticOptimization}.

At small budgets, finally, the gain of all probes approaches a constant of order one (\cref{fig:gain}). In this regime each squeezed mode contains mainly photon pairs, whose correlations already enhance the information per photon. For a single parameter, for example, a squeezed vacuum sent into a GWS eigenchannel with eigenvalue $\lambda$ gives $\mathcal F^Q=8\lambda^2\bar n(\bar n+1)$~\cite{rachbauer2024find}, twice the value $4\lambda^2\bar n$ of coherent light in the same channel at small $\bar n$.

\begin{figure}[!htbp]
\centering
\includegraphics[width=\textwidth]{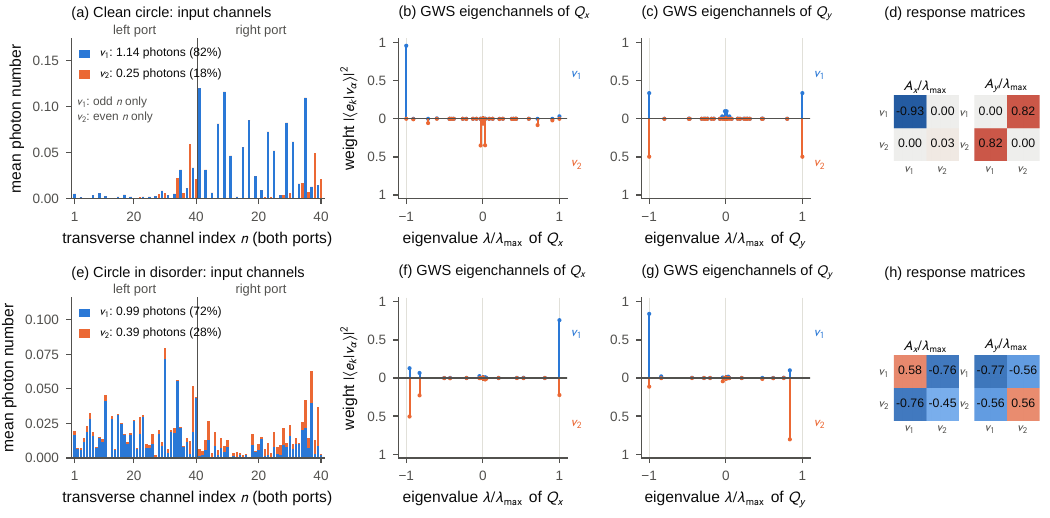}
\caption[Anatomy of the optimal localization probes.]{Anatomy of the probes selected at $\bar n_0$ for the clean circle (a--d) and the circle in disorder (e--h). (a,e)~Mean photon number in each incident channel, resolved into the contributions of the two squeezed wavefronts $v_1$ (blue) and $v_2$ (orange). Channels are labeled by the transverse mode index $n$ of the left and right ports. (b,c,f,g)~Decomposition of $v_1$ (upward stems) and $v_2$ (downward stems) into the eigenchannels $e_k$ of the GWS operators $Q_x$ and $Q_y$, plotted against the eigenvalue in units of the largest eigenvalue modulus $\lambda_{\max}$. (d,h)~Response matrices $A_\mu=\mathrm{Re}(V^\dagger Q_\mu V)$, in units of $\lambda_{\max}$ of $Q_\mu$. Diagonal elements are the phase-shift rates of the individual wavefronts, off-diagonal elements their coupling. The entries $t=\|(\id-VV^\dagger)Q_\mu v_\alpha\|/\lambda_{\max}$ are the rates at which a parameter change scatters light out of the wavefront $v_\alpha$ of each row into the tangent vacuum modes of \cref{eq:SuppTangentLeak}.}
\label{fig:anatomy}
\end{figure}

The structure of the optimal probes shows how the rank condition is met in practice. \Cref{fig:anatomy} shows how the two localization probes selected at $\bar n_0$ encode the two coordinates. In the clean waveguide [\cref{fig:anatomy}(a--d)], the target lies on the waveguide axis. A displacement $x$ along the axis preserves the mirror symmetry $y\to W-y$ and therefore couples only transverse modes of equal parity, whereas a transverse displacement $y$ couples, to first order, only modes of opposite parity. The optimizer exploits this by choosing two wavefronts of opposite parity. The first, $v_1$, carries most of the photons and has most of its weight on the most sensitive GWS eigenchannel of $Q_x$ [\cref{fig:anatomy}(b)], so that $x$ acts on it as a phase shift. The second, $v_2$, is chosen such that $Q_y$ maps $v_1$ almost entirely onto it [\cref{fig:anatomy}(c)], so that $y$ acts as a coupling between the two. Accordingly, $A_x$ is diagonal and $A_y$ is purely off-diagonal [\cref{fig:anatomy}(d)]. These two responses are orthogonal, so that the two coordinates are estimated independently, both at the Heisenberg rate. The wavefronts are thus not chosen one per parameter: $v_2$ serves $y$ through its coupling to $v_1$.

In disorder [\cref{fig:anatomy}(e--h)], the mirror symmetry is broken, and both generators couple all channels. The optimizer nevertheless finds two wavefronts that are each highly sensitive to both coordinates [\cref{fig:anatomy}(f,g)]. Both coordinates now produce phase shifts as well as couplings [\cref{fig:anatomy}(h)], but their responses, weighted with $\sinh^2(r_\alpha+r_\beta)$ as in the homodyne Fisher matrix of \cref{eq:HomodyneIdentity}, remain nearly orthogonal: for the values in \cref{fig:anatomy}(h), the cosine of the angle between them is below $0.1$ in magnitude. The probes for the complex shape and the ellipse are shown in Appendix~\ref{sec:ProbeStructure}.

\FloatBarrier
\subsection{Homodyne readout of the squeezed wavefronts}
\label{subsec:OptimalMeasurements}

\begin{figure}[t]
\centering
\includegraphics{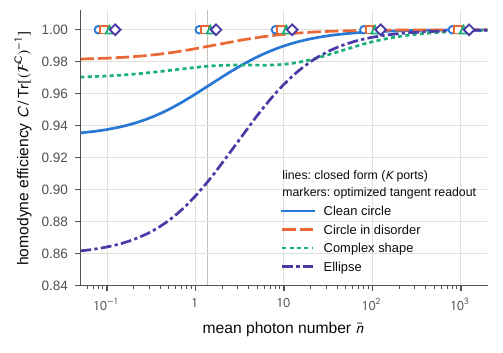}
\caption[Efficiency of homodyne detection.]{Efficiency $C/\Tr[(\mathcal F^{\rm C})^{-1}]$ of homodyne detection relative to the quantum bound for the full-rank probes of the four tasks, with the probe shape held fixed as $\bar n$ varies. The probes are those of \cref{tab:ScenarioComparison} for the clean and disordered circle and for the ellipse, and that of \cref{tab:ScalableConstructions} for the complex shape. Lines: closed-form setting of \cref{eq:PhaseLaw} on the $K$ squeezed ports. Markers: optimized tangent-space readout of the $K$ squeezed ports and $pK$ tangent ports, $m=6$, $6$, $8$, and $15$ modes. The vertical line marks $\bar n_0$.}
\label{fig:efficiency}
\end{figure}

After investigating the probes that achieve simultaneous Heisenberg scaling for all parameters, we study the best homodyne setup that allows us to (almost) saturate the QCRB. As we mentioned earlier (cf.~\cref{eq:MeasurementNetwork}), we implement a linear optics network that first undoes the calibrated scattering and preparation. Afterwards, a closed-form readout can be provided that measures only the $K$ squeezed outputs, i.e., those obtained from setting $U_{\rm r}=\id$ in \cref{eq:MeasurementNetwork} and choosing the local-oscillator phases as
\be
\tan\phi_\alpha=e^{-2r_\alpha}.
\label{eq:PhaseLaw}
\ee
This phase tilts the detector away from the minimum of the noise ellipse so that a small rotation changes the detected noise to first order. The diagonal entries of $A_\mu$ change the individual homodyne variances, and the off-diagonal entries change the cross-covariances. For arbitrary squeezing strengths, the resulting classical Fisher matrix is exactly
\begin{equation}
\mathcal F^{\rm C}_{\mu\nu}
=2\sum_{\alpha,\beta=1}^K\sinh^2(r_\alpha+r_\beta)
(A_\mu)_{\alpha\beta}(A_\nu)_{\alpha\beta} ,
\label{eq:HomodyneIdentity}
\end{equation}
which is the full real-symmetric term of the QFIM (\cref{eq:SuppExactDecomposition} and Appendix~\ref{sec:SuppMeasurement}). For the fixed-fraction probes, it contains all of the $\bar n^2\mathcal F^{(2)}$ term. When that term has full rank, $K$ homodyne detectors thus recover the leading quantum precision for all parameters, even when the finite-budget Berry curvature is nonzero. For a single mode and a phase-like parameter, homodyne detection is known to attain the QFI of a squeezed vacuum~\cite{Oh2019}, and for one parameter in a generic passive multimode network, the optimal Gaussian strategy is a single squeezed vacuum read out by homodyne detection of that mode~\cite{Matsubara2019}. \Cref{eq:HomodyneIdentity} generalizes these results to several squeezed modes with unequal squeezing and to several parameters, even when encoded through complex scattering.

At fixed budget $\bar n_0$, the prescribed setting achieves more than $90\%$ efficiency for the full-rank probes shown in \cref{fig:efficiency}, and the efficiency approaches unity with a gap of order $1/\bar n$. In this case, however, we also include further detected tangent modes and have to optimize the mode-matching network $U_{\rm r}$ and the local-oscillator phases. The resulting summed variance bounds agree with the QFIM bounds to numerical precision for the four main tasks (\cref{fig:efficiency,tab:ScenarioComparison}). Additional tangent modes also supply the missing information in the one-wavefront complex-shape probe, whose single squeezed output has a rank-one Fisher matrix. At large $\bar n$, rotations of order $e^{-2r_\alpha}$ already change the squeezed-output sensitivity appreciably, so calibration of the operating point must keep pace with the squeezing.

The selected probes have negligible incompatibility at $\bar n_0$ (\cref{tab:ScenarioComparison}). Appreciable incompatibility occurs in a separate four-parameter example with $60$ channels, where the optimized homodyne cost is still within $0.33\%$ of the QFIM bound (Appendix~\ref{sec:AppendixCrossChecks}).

\subsection{Take-home messages}
\label{subsec:TakeHome}

In summary, even though our four case studies differ in symmetry, disorder, and number of parameters, they lead to common conclusions that we expect to hold for multiparameter estimation in other complex media with full channel control.
\begin{enumerate}
\item A few optimized squeezed wavefronts can improve joint-estimation precision beyond optimal classical illumination, even at photon budgets of order unity. For probes with Heisenberg scaling in every parameter direction, the quantum gain grows linearly with the mean photon number.
\item For zero-displacement probes, $K$ squeezed wavefronts can give quadratic Fisher information for at most $K(K+1)/2$ independent parameter directions. All four tasks reach full rank with the minimum $K$ allowed by this count.
\item Optimal probes encode different parameters in different quadratic responses, namely phase shifts of individual squeezed wavefronts and couplings between them, which symmetry or multiple scattering keeps (nearly) orthogonal.
\item Simultaneous estimation comes at practically no extra cost. Incompatibility fades as $1/\bar n$ for probes with Heisenberg scaling, and it costs less than one percent of precision for all probes studied here.
\item Homodyne detection of the squeezed outputs recovers the full quadratic information. For the four tasks, adding tangent outputs recovers the finite-budget quantum bound to numerical precision.
\end{enumerate}

\FloatBarrier
\section{Discussion and conclusions}
\label{sec:Conclusion}

In this work, we have studied how squeezed light can improve the estimation of several properties of a target embedded (or not) in a complex scattering medium at a limited photon budget. We have observed that a classical calibration of the local scattering response specifies both the preparation and readout of squeezed probes for joint optical estimation. The projected generators identify how each target parameter changes the squeezed fluctuations and whether these changes distinguish all the parameters at the Heisenberg rate. A prescribed homodyne setting extracts the full real-symmetric contribution to the quantum Fisher information, and at most a few additional tangent modes recover the full quantum bound in all tasks studied here.
The same construction applies to the clean and disordered waveguide examples because the scattering enters through the calibrated matrices.

Our protocols estimate all parameters simultaneously. Alternatively, each parameter could be estimated individually, with a probe and a measurement dedicated to it~\cite{rachbauer2024find}. With optimal probes and measurements, both strategies reach Heisenberg scaling. Which of them is preferable in a practical scenario depends on the concrete resources available, such as the number of squeezed modes, the photon dose tolerated by the sample, and the number of repetitions, and has to be determined by a dedicated optimization~\cite{HumphreysMultiphasePRL,Baumgratz_Datta2016,Knott2016Local,Nichols_2018}. Simultaneous estimation, however, obtains all $p$ parameters from the same repetitions, whereas individual estimation requires a separate set of repetitions for each parameter. 

The same GWS matrices $Q_\mu$ and the correlation functions of \cref{eq:QGTCorrelators} also apply to non-Gaussian probes, which we have tested for comparison. A numerical investigation at $\bar n=10$ favors the Gaussian family within the tested candidates: for disordered-circle localization data, the best non-Gaussian candidate found, the twin-Fock state $\ket{5,5}$ with exactly five photons in each of two modes~\cite{Lucke2011Twin}, has a cost $2.4$ times higher than the best rank-three Gaussian probe. 
Additionally, we have also tested the robustness of our conclusions when changing some key physical parameters. Specifically, we have verified that the squeezed cost remains below the coherent benchmark even when scanning the wavenumber, the refractive index, and the size of the scatterer (cf.~Appendix~\ref{sec:AppendixScans}), and independent data sets with $20$, $60$, and $100$ channels show the same ordering, with comparable gains (Appendix~\ref{sec:AppendixCrossChecks}). 

The present description assumes unitary scattering, pure probes, and access to all channels. Loss and partial channel access make the transformation of the light nonunitary. Quantum enhancement is then generically limited to a constant factor at large photon numbers~\cite{Escher2011General,Demkowicz_Dobrza_ski_2015}, so the gains at moderate budgets, which are already substantial here, become the relevant figure of merit. As an indication of the sensitivity to loss, for a single squeezed mode with a phase-like response at $\bar n_0$, the gain of optimally tuned homodyne detection over coherent light subject to the same loss drops from $4.8$ without loss to $2.9$ and $2.0$ for detection efficiencies of $90\%$ and $80\%$, respectively. Uniform detection loss acts only on the reduced covariance matrix of the detected modes and can therefore be included directly in the readout optimization of \cref{subsec:OptimalMeasurements}. Mixed probes, instead, require the general weak-commutativity condition given in Appendix~\ref{sec:SuppCompatibility}. 

Our findings are relevant for applications in which several properties of a light-sensitive sample, such as the position, orientation, and shape of a particle or of a biological structure, have to be determined at a limited photon dose~\cite{Taylor2013,TaylorBowen2016,Casacio2021Quantum}, and they specify the resources that an experimental implementation requires.
On the experimental side, the required ingredients are established: a few squeezed modes with up to $8.7$~dB of squeezing each at the reference budget, programmable passive networks for spatial modes~\cite{Reck1994,Clements2016,Labroille2014}, control of quantum light through scattering media~\cite{Smolka2009,LibBromberg2022}, and multimode homodyne detection. It is also worth emphasizing that weaker squeezing still pays off: with the probe shapes of \cref{fig:gain} held fixed, which can only underestimate the gain of probes optimized at the lower budget, the full-rank designs gain a factor of about $1.5$--$2$ at the budget of a single $3$-dB squeezed vacuum ($\bar n\simeq0.12$) and of about $1.8$--$2.6$ at that of a $6$-dB squeezed vacuum ($\bar n\simeq0.56$). As in classical wavefront shaping, the readout presupposes a measured scattering matrix at the operating point and a local-oscillator phase stability that tightens with the squeezing, so that adaptive refinement of the operating point will be needed at large budgets. Integrating these elements in a controlled scattering platform represents thus, in the light of our findings, a promising route for experimental implementation of multiparameter sensing with scattered quantum light.

\begin{backmatter}
\bmsection{Funding} This work was supported by the National Natural Science Foundation of China (No. 12125402, No. 12534016, and No. 12405005), and Beijing Natural Science Foundation (Grant No. Z240007). S.L. acknowledges the China Postdoctoral Science Foundation (No. 2023M740119). This research was funded in whole or in part by the Austrian Science Fund (FWF)  [\href{https://doi.org/10.55776/P35810}{10.55776/P35810}], [\href{https://doi.org/10.55776/P36633}{10.55776/P36633}], [\href{https://www.fwf.ac.at/en/research-radar/10.55776/PIN7240924}{10.55776/PIN7240924}]. G.V. also acknowledges support from the Grant No. RYC2024-048278-I funded by MCIU/AEI/10.13039/501100011033 and FSE+.

\bmsection{Acknowledgments}

\bmsection{Disclosures} The authors declare no conflicts of interest. We acknowledge the use of AI-based tools for language editing to improve clarity, for AI-assisted preparation of the illustrative figures, and for supplementary verification of the derivations. The scientific questions, results, proofs, and conclusions are the authors' own, and the authors take full responsibility for the content of this paper.

\bmsection{Data availability} Data and numerical code underlying the results will be made available upon reasonable request or in a public repository upon publication.

\bmsection{Appendix contents} In Appendix~\ref{sec:AppendixQWS} we discuss the second-quantized Wigner--Smith generators and the resulting expressions for the QFIM and the Berry curvature, and we introduce the quantum Cram\'er--Rao bound together with the conditions under which it can be attained. In Appendix~\ref{sec:GaussianParametrization} we recall the description of Gaussian states and collect the formulas used to evaluate Gaussian probe families. In Appendix~\ref{sec:NumericalMethods} we describe the numerical model, the optimization and certification protocol, the parameter scans of the centered circular scatterer, and the cross-checks at different mode numbers. In Appendix~\ref{sec:ProbeStructure} we present the structure of the selected probes through their pair-creation matrix and their covariance matrix. In Appendix~\ref{sec:SuppScaling} we derive the exact decomposition of the QFIM and its scaling with the photon number and certify the coherent benchmark, and in Appendix~\ref{sec:SuppMeasurement} we derive the Fisher information of the homodyne readout and describe the tangent vacuum modes.
\end{backmatter}

\appendix

\section{Quantum Wigner--Smith generators and multiparameter precision bounds}
\label{sec:AppendixQWS}

This appendix derives the second-quantized form of the QWS generators and the expressions for the QFIM and the Berry curvature used in \cref{subsec:QFIM}. It then states the multiparameter quantum Cram\'er--Rao bound for general states of light and the conditions under which it can be attained.

\subsection{Second quantization of the generalized Wigner--Smith operators}

The scattering of the light is described by the unitary operator $\hat U(\Bth)$, with $\hat U^\dagger\vecaop \hat U=S\vecaop$ (\cref{subsec:QFIM}). Differentiating this relation with $\partial_\mu\hat U=i\hat U\hat Q_\mu$ from \cref{eq:QWSGenerator} gives $(\partial_\mu S)\vecaop=-i S [\hat Q_\mu,\vecaop]$, that is,
\be
[\hat Q_\mu,\hat a_k]=-\sum_{l=1}^{N}(Q_\mu)_{kl} \hat a_l ,
\label{eq:AppQWSDerivative}
\ee
with the GWS operator $Q_\mu=-iS^\dagger\partial_\mu S$ of \cref{eq:GWSOperator}. Since $[\hat a_i^\dagger\hat a_j,\hat a_k]=-\delta_{ik}\hat a_j$, the quadratic operator $\sum_{ij}(Q_\mu)_{ij}\hat a_i^\dagger\hat a_j$ has the same commutators with all $\hat a_k$ as $\hat Q_\mu$, and because both operators are Hermitian, the same holds for all $\hat a_k^\dagger$. Their difference therefore commutes with all mode operators and is a multiple of the identity, which proves \cref{eq:SecondQuantizedQWS}. The constant depends on the phase convention of $\hat U(\Bth)$ and equals, for example, $\tfrac12\Tr Q_\mu$ for the symmetrically ordered form of Ref.~\cite{rachbauer2024find}. It drops out of all variances and commutators. In the same way, the relation $[\hat a_i^\dagger\hat a_j,\hat a_k^\dagger\hat a_l]=\delta_{jk}\hat a_i^\dagger\hat a_l-\delta_{il}\hat a_k^\dagger\hat a_j$ shows that the commutator of two generators is again quadratic,
\be
[\hat Q_\mu,\hat Q_\nu]=\sum_{i,j=1}^{N}\left([Q_\mu,Q_\nu]\right)_{ij}\hat a_i^\dagger\hat a_j .
\label{eq:AppCommutator}
\ee

\subsection{Quantum Fisher information matrix and Berry curvature}

For a pure state $\ket{\Psi(\Bth)}$, the QFIM and the Berry curvature are the real and imaginary parts of the quantum geometric tensor (QGT)~\cite{liu2020quantum},
\be
\chi_{\mu\nu}=\bra{\partial_\mu\Psi}\left(\id-\ket{\Psi}\bra{\Psi}\right)\ket{\partial_\nu\Psi},
\qquad
\mathcal F^Q_{\mu\nu}=4 \mathrm{Re} \chi_{\mu\nu},
\qquad
\Omega^{\rm B}_{\mu\nu}=2 \mathrm{Im} \chi_{\mu\nu}.
\label{eqn:QGT}
\ee
The QFIM measures how distinguishable two neighboring output states are, because their overlap is $|\braket{\Psi(\Bth)}{\Psi(\Bth+\mathrm d\Bth)}|^2\simeq1-\tfrac14\sum_{\mu\nu}\mathcal F^Q_{\mu\nu}\mathrm d\theta_\mu\mathrm d\theta_\nu$~\cite{BraunsteinCaves1994}. Inserting the tangent vectors $\ket{\partial_\mu\Psi}=i\hat U\hat Q_\mu\ket{\Psi_{\rm in}}$ of \cref{eq:QWSGenerator} into \cref{eqn:QGT} and using $\hat U^\dagger\hat U=\id$, we find that the QGT is the covariance matrix of the QWS generators in the incident light,
\be
\chi_{\mu\nu}=\ex{\Delta\hat Q_\mu\Delta\hat Q_\nu}_{\rm in},
\label{eq:QGTQWS}
\ee
whose real and imaginary parts give \cref{eq:QFIMMetric,eq:BerryQWS}. With \cref{eq:SecondQuantizedQWS}, this covariance separates into the classical scattering data and correlation functions of the probe,
\be
\chi_{\mu\nu}=\sum_{i,j,k,l=1}^{N}(Q_\mu)_{ij}(Q_\nu)_{kl} 
\mathrm{Cov}_{\rm in}\!\left(\hat a_i^\dagger\hat a_j,\hat a_k^\dagger\hat a_l\right),
\label{eq:QGTCorrelators}
\ee
with $\mathrm{Cov}_{\rm in}(\hat A,\hat B)=\ex{\hat A\hat B}_{\rm in}-\ex{\hat A}_{\rm in}\ex{\hat B}_{\rm in}$. 

The Berry curvature, instead, depends only on the first-order coherence matrix $\ex{\hat a_i^\dagger\hat a_j}_{\rm in}$ of the probe,
\be
\Omega^{\rm B}_{\mu\nu}=\sum_{i,j=1}^{N}\left(-i[Q_\mu,Q_\nu]\right)_{ij}\ex{\hat a_i^\dagger\hat a_j}_{\rm in}.
\label{eq:AppBerryCorrelators}
\ee
Since this matrix is positive semidefinite with trace $\bar n$, the Berry curvature obeys $|\Omega^{\rm B}_{\mu\nu}|\leq\bar n \|[Q_\mu,Q_\nu]\|_\infty$, where $\|\cdot\|_\infty$ denotes the spectral norm, that is, the largest singular value. Commuting GWS matrices therefore make every probe compatible, whereas for noncommuting ones compatibility becomes a property of the probe.

For a multimode coherent state $\ket{\boldsymbol\alpha}$, normal ordering gives $\mathrm{Cov}(\hat a_i^\dagger\hat a_j,\hat a_k^\dagger\hat a_l)=\delta_{jk} \alpha_i^\ast\alpha_l$, and \cref{eq:QGTCorrelators} becomes
\be
\chi^{\rm coh}_{\mu\nu}=\boldsymbol\alpha^\dagger Q_\mu Q_\nu\boldsymbol\alpha
=(\partial_\mu\boldsymbol\alpha^{\rm out})^\dagger \partial_\nu\boldsymbol\alpha^{\rm out},
\label{eq:AppCoherentQGT}
\ee
where the second form follows from \cref{eq:GWSOperator} and $S^\dagger S=\id$. Its real part gives \cref{eq:CoherentQFIMGeneral}, and its imaginary part gives $\Omega^{\rm B,coh}_{\mu\nu}=2 \mathrm{Im}(\boldsymbol\alpha^\dagger Q_\mu Q_\nu\boldsymbol\alpha)$. For a fixed wavefront, both grow in proportion to $\bar n=\boldsymbol\alpha^\dagger\boldsymbol\alpha$, so that the incompatibility index $\eta$ of a coherent probe, defined in \cref{eq:EtaIndex}, does not depend on the photon number, unlike that of the squeezed probes of \cref{subsec:PhotonScaling}.

\subsection{Quantum Cram\'er--Rao bound and its attainability}
\label{sec:SuppCompatibility}

For $M$ independent repetitions, the covariance matrix $\mathbf\Sigma$ of any locally unbiased estimator obeys the multiparameter quantum Cram\'er--Rao bound of \cref{eq:QCRB},
\be
\mathbf\Sigma\geq\frac{1}{M}\left(\mathcal F^Q\right)^{-1},
\qquad\text{so that}\qquad
\sum_{\mu=1}^{p}\mathrm{Var}(\hat\theta_\mu)\geq\frac{C}{M},
\label{eq:AppQCRB}
\ee
with the cost $C$ of \cref{eq:TraceQCRB}. For a general, possibly mixed state $\varrho_{\Bth}$, the QFIM is defined through the symmetric logarithmic derivatives (SLDs) $L_\mu$. These Hermitian operators play the role that the derivative of the log-likelihood plays in classical statistics, and they are defined by
\be
\partial_\mu\varrho=\tfrac{1}{2}\left(\varrho L_\mu+L_\mu\varrho\right),
\qquad
\mathcal F^Q_{\mu\nu}=\tfrac{1}{2}\Tr\left[\varrho\{L_\mu,L_\nu\}\right].
\label{eq:SuppSLD}
\ee
For a pure state, $L_\mu=2(\ket{\partial_\mu\Psi}\bra{\Psi}+\ket{\Psi}\bra{\partial_\mu\Psi})$ and $\Tr[\varrho L_\mu L_\nu]=4\chi_{\mu\nu}=\mathcal F^Q_{\mu\nu}+2i \Omega^{\rm B}_{\mu\nu}$, in agreement with \cref{eqn:QGT}.

For a single parameter, the bound can always be attained in the limit of many repetitions, by measuring in the eigenbasis of the SLD and processing the data with a maximum-likelihood estimator~\cite{BraunsteinCaves1994,parisMetrev09}. For several parameters, the SLDs generally do not commute, and the measurements that are optimal for the individual parameters may be incompatible. The matrix bound of \cref{eq:AppQCRB} can then be attained asymptotically, by collective measurements on many copies of the state, if and only if the weak-commutativity condition
\be
\Tr\left[\varrho [L_\mu,L_\nu]\right]=0
\label{eq:SuppWeakCommutativity}
\ee
holds for all $\mu$ and $\nu$~\cite{Matsumoto_2002,holevo2011probabilistic,liu2020quantum}. For pure states, $\Tr[\varrho[L_\mu,L_\nu]]=4i \Omega^{\rm B}_{\mu\nu}$, so that this condition reduces to the vanishing of the Berry curvature, $\Omega^{\rm B}_{\mu\nu}=-i\ex{[\hat Q_\mu,\hat Q_\nu]}_{\rm in}=0$, which is the compatibility condition of \cref{subsec:QFIM}. When it holds, a projective measurement built from the local tangent space $\mathrm{span}\{\ket{\Psi},\ket{\partial_{\theta_1}\Psi},\ldots,\ket{\partial_{\theta_p}\Psi}\}$ attains the bound locally~\cite{Matsumoto_2002}. Such a measurement is in general not Gaussian~\cite{Nichols_2018}, but for all selected probes of this work the tangent-space homodyne readout of \cref{subsec:OptimalMeasurements} attains the bound numerically.

The Holevo Cram\'er--Rao bound $C_{\rm H}$ gives the asymptotically attainable lower bound on $M$ times the summed variance, allowing collective measurements on the output states~\cite{holevo2011probabilistic,Demkowicz_Dobrza_ski_2020,AlbarelliFrielDatta2019}. How far it lies above $C$ is controlled by the normalized incompatibility index $\eta$ of \cref{eq:EtaIndex}, which vanishes if and only if the Berry curvature vanishes. Since the QGT is positive semidefinite, $\mathcal F^Q+2i\Omega^{\rm B}=4\chi\geq0$, the index cannot exceed $1/2$, and evaluating the Holevo bound for the estimator built from the SLDs gives~\cite{Carollo2019,Tsang2020}
\be
C\leq C_{\rm H}\leq(1+2\eta) C\leq2C ,
\label{eq:HolevoSandwich}
\ee
with the same relation for any weighted sum of the variances. By \cref{eq:AppBerryCorrelators}, the Berry curvature grows at most linearly with $\bar n$. Thus $\eta=\mathcal O(1/\bar n)$ if the QFIM grows quadratically in every parameter direction. 

\section{Gaussian-state toolbox}
\label{sec:GaussianParametrization}

This appendix summarizes some key properties of Gaussian states and describes in more detail the probe families that we consider, collecting also the formulas used to optimize over these families in our problem.

\subsection{Gaussian probe families}

Here we briefly recap the framework of Gaussian states, which are also the main class of states used throughout the work as probe state families and are also maintained by the encoding. 
It is convenient to consider the quadratures $\hat q_j=(\hat a_j+\hat a_j^\dagger)/\sqrt2$ and $\hat p_j=(\hat a_j-\hat a_j^\dagger)/(i\sqrt2)$ of all $N$ channels and collect them in the vector $\hat R=(\hat q_1,\ldots,\hat q_N,\hat p_1,\ldots,\hat p_N)^{T}$. This way, 
the canonical commutation relations can be compactly written as $[\hat R_j,\hat R_k]=i(\Omega_s)_{jk}$ with the symplectic form $\Omega_s=\left(\begin{smallmatrix}0&\id_N\\-\id_N&0\end{smallmatrix}\right)$. A Gaussian quantum state $\varrho$ is fully specified by the quantities:
\begin{equation}
    \begin{aligned}
        \vec d_\varrho &=\ex{\hat R}_\varrho , \\
        [\Cov_\varrho]_{jk}&=\tfrac12\ex{\{\Delta\hat R_j,\Delta\hat R_k\}_\varrho} ,
    \end{aligned}
\end{equation}
where $\vec d_\varrho$ is the vector of first moments and $\Gamma_\varrho$ is the covariance matrix, with $\Cov_{\rm vac}=\id_{2N}/2$ for the vacuum. Coherent states, $\ket{\boldsymbol\alpha}=\hat D(\boldsymbol\alpha)\ket{\mathbf 0}$, are generated from the vacuum by the displacement operator $\hat D(\boldsymbol\alpha)=\exp(\vecaop^\dagger\boldsymbol\alpha-\boldsymbol\alpha^\dagger\vecaop)$. They have the same covariance matrix as the vacuum and the first moments $\vec d=\sqrt2\,(\mathrm{Re}\,\boldsymbol\alpha,\mathrm{Im}\,\boldsymbol\alpha)$. A single-mode squeezed vacuum $\hat S(r)\ket{0}$, generated from the vacuum by the squeezing operator $\hat S(r)=\exp[\tfrac{r}{2}(\hat a^2-\hat a^{\dagger 2})]$ of \cref{subsec:ProbeFamilies}, has instead zero first moments and the covariance matrix $\diag(e^{-2r},e^{2r})/2$ in the quadratures $(\hat q,\hat p)$ of its mode, so that the noise of one quadrature lies below the vacuum level at the expense of the conjugate one.
For a Gaussian state, the mean photon number is given by
\be
\bar n=(\Tr\Cov+\vec d^{T}\vec d-N)/2 .
\ee
An $N\times N$ passive unitary mode matrix is such that $\hat U_{\rm p}^\dagger\vecaop \hat U_{\rm p}=U_{\rm p}\vecaop$, and in particular it
preserves the Gaussianity of the state. Let $V\in\mathbb C^{N\times K}$ be its first $K$ columns. The network routes squeezer $\alpha$ onto the collective wavefront $v_\alpha$, the $\alpha$-th column of $V$,
\be
\hat U_{\rm p}(V) \hat a_\alpha^\dagger \hat U_{\rm p}^\dagger(V)=\sum_{i=1}^{N}V_{i\alpha}\hat a_i^\dagger,
\qquad
V^\dagger V=\id_K .
\label{eq:PassiveModeMap}
\ee
Only $V$ enters the probe state, since the remaining columns of $U_{\rm p}$ act on vacuum. By the Bloch--Messiah decomposition, every pure Gaussian state with zero mean field can be prepared by single-mode squeezers followed by a passive network~\cite{Braunstein2005}. The family of \cref{eq:FixedKGaussianProbe} with $K=N$ therefore contains all such states, and $K<N$ only limits the number of squeezed modes.

An optional displacement after the squeezers and before the passive network adds a mean field while preserving the covariance, a standard parametrization of pure Gaussian probes~\cite{rachbauer2024find}. This gives the displaced family
\bea
\ket{\psi_K}&=\hat U_{\rm p}\hat D(\boldsymbol\beta)\left[\prod_{\alpha=1}^{K}\hat S_\alpha(r_\alpha)\right]\ket{\mathbf 0},\\
\bar n&=\sum_{\alpha=1}^{K}\sinh^2r_\alpha+\boldsymbol\beta^\dagger\boldsymbol\beta ,
\label{eq:DisplacedRankKGaussianProbe}
\eea
with the multimode displacement operator $\hat D(\boldsymbol\beta)=\exp(\vecaop^\dagger\boldsymbol\beta-\boldsymbol\beta^\dagger\vecaop)$. Conjugating the displacement generator with the passive network shows that a displacement applied before the network is equivalent to the rotated displacement $U_{\rm p}\boldsymbol\beta$, which has the same norm, applied after it,
\be
\hat U_{\rm p}\hat D(\boldsymbol\beta)
= \hat D(U_{\rm p}\boldsymbol\beta)\hat U_{\rm p}.
\label{eq:SuppPassiveDisplacement}
\ee
The displacement therefore amounts to an arbitrary coherent amplitude on all $N$ channels, with a component inside the span of the squeezed wavefronts and a component along one further direction outside it. Restricting the displacement to the span would exclude relevant probes, such as the displaced two-wavefront ellipse probe of \cref{subsec:FixedBudgetResults}, whose coherent amplitude lies almost entirely outside it. For $K=N$, \cref{eq:DisplacedRankKGaussianProbe} contains every pure $N$-mode Gaussian state, and for $\vec r=0$ it reduces to the coherent states.

\subsection{Generator covariances from two-point functions}
\label{sec:SuppGaussianMoments}

For zero-displacement Gaussian probes, all quantities follow from the two-point functions $\mathcal N_{ij}=\ex{\hat a_i^\dagger\hat a_j}$ and $\mathcal P_{ij}=\ex{\hat a_i\hat a_j}$, with $\mathcal N=\mathcal N^\dagger$ and $\mathcal P=\mathcal P^{T}$. The latter describe the photon pairs created by the squeezers. Since the generators $\hat Q_\mu=(\vecaop^\dagger)^{T}Q_\mu\vecaop$ are quadratic in the mode operators, Wick's theorem on the zero-mean Gaussian state gives
\bea
\ex{\Delta\hat Q_\mu \Delta\hat Q_\nu}
&= \Tr\left[Q_\mu\left(\id+\mathcal N^{T}\right)Q_\nu \mathcal N^{T}\right]\\
&\mathrel{\phantom{=}}+ \Tr\left[Q_\mu^{T}\mathcal P^{\dagger}Q_\nu \mathcal P\right],
\label{eq:SuppWickCovariance}
\eea
where, for the fixed-rank family of \cref{eq:FixedKGaussianProbe} with occupations $n_\alpha=\sinh^2 r_\alpha$,
\bea
\mathcal N&=V^{\ast}\diag(n_\alpha)V^{T},\\
\mathcal P&=-V\diag\left[\sqrt{n_\alpha(n_\alpha+1)}\right]V^{T}.
\label{eq:SuppFixedKNM}
\eea
On the collective wavefronts, the pair correlations thus have the magnitude $\sinh r_\alpha\cosh r_\alpha=\sqrt{n_\alpha(n_\alpha+1)}$, and they are responsible for the quadratic photon-number scaling of \cref{subsec:PhotonScaling}.

\section{Numerical methods}
\label{sec:NumericalMethods}

This appendix describes how the numbers of \cref{sec:Results} were obtained and tested, starting with the waveguide model from which the scattering matrices and the GWS operators are computed (Appendix~\ref{sec:AppendixModel}). Afterwards, in Appendix~\ref{sec:SuppProtocol} we state the optimization problem and the protocol that produced the reported probes and measurements, and in Appendices~\ref{sec:AppendixScans} and \ref{sec:AppendixCrossChecks} we present additional tests.

\subsection{Numerical model}
\label{sec:AppendixModel}

Our numerical examples use a two-port waveguide of width $W$ with hard-wall (Dirichlet) boundaries, operated at the wavenumber $k=40.2 \pi/W$. Each port then supports $\lfloor kW/\pi\rfloor=40$ propagating channels, namely the transverse modes $n=1,\ldots,40$ with $n\pi/W<k$, while all higher modes are evanescent. The value $kW/\pi=40.2$ lies between two channel thresholds, so that no channel is at cutoff, where the flux normalization would become singular. Hard walls are exact for metallic waveguides and idealize the confinement in planar photonic structures. The scattering matrices are computed with a two-dimensional finite-element model of the waveguide implemented in NGSolve~\cite{Schoeberl1997Netgen,Schoeberl2014NGSolve}. The channel amplitudes are defined in the empty leads, far enough from the scatterers for evanescent fields to have decayed. The GWS operators are obtained by finite differences from the scattering matrices at the operating point and at slightly displaced parameter values, as is also done in experiments~\cite{Ambichl2017GWS,Horodynski2020}. Independent data sets with $N=20$, $60$, and $100$ channels serve as cross-checks (Appendix~\ref{sec:AppendixCrossChecks}).

The waveguide length is $L=W$, which corresponds to $20.1$ wavelengths. The refractive index of the targets and of the background scatterers is $N_r=1.44$, with no absorption. The background scatterers are randomly placed circles of radius $0.01 W$, the number of which is given in \cref{tab:ModelParameters}, together with the target of each task. 
The complex-shaped target is a polygon whose vertices at the operating point are $(-0.02,0.06),\allowbreak (-0.04,0.03),\allowbreak (0,0.03),\allowbreak (0.025,-0.05),\allowbreak (0.08,0.09),\allowbreak (0.04,0.04)$ in units of $W$ relative to one of the randomly drawn positions.
The orientation angle $\delta$ rotates the polygon in the plane of the waveguide, in the clockwise direction for positive $\delta$. At the operating point the elliptical target is circular, $a=b=0.05 W$, with the semi-axis $a$ along $x$ and the semi-axis $b$ along $y$.

\begin{table}[!ht]
\centering
\caption{Target and number of background scatterers of the four $80$-channel tasks.}
\label{tab:ModelParameters}
\footnotesize
\setlength{\tabcolsep}{4pt}
\begin{tabular}{llc}
\toprule
Task & Target at $\Bth_0$ & Background scatterers \\
\midrule
Clean circle & circle, $r=0.1 W$ & $0$ \\
Circle in disorder & circle, $r=0.04 W$& $20$ \\
Complex shape & polygon, vertices in text & $10$ \\
Ellipse & ellipse, $a=b=0.05 W$ & $20$ \\
\bottomrule
\end{tabular}
\end{table}

The costs in \cref{tab:ScenarioComparison,tab:ScalableConstructions} use the dimensionless coordinates of \cref{subsec:QFIM}, with lengths divided by $W$ and angle expressed as a numerical value in radians. The derivative $\partial_\mu S$ in \cref{eq:GWSOperator} is obtained by the finite difference $[S(\theta_\mu+\Delta\theta_\mu)-S(\theta_\mu-\Delta\theta_\mu)]/(2\Delta\theta_\mu)$ at the operating point, with the steps $\Delta x=\Delta y=10^{-6}$ wavelengths, $\Delta a=\Delta b=10^{-5} W$, and $\Delta\delta=\pi/1000$.

\subsection{Optimization and certification protocol}
\label{sec:SuppProtocol}

At a fixed photon budget $\bar n$, the search over all pure Gaussian probes reads
\bea
\underset{\vec d,\Cov}{\text{minimize}}& \quad
C[\vec d,\Cov]\\
\text{subject to}& \quad
\bar n[\vec d,\Cov]=\bar n,\\
&\Cov=\tfrac{1}{2}\mathcal T\mathcal T^{T},\\
&\mathcal T\Omega_s\mathcal T^{T}=\Omega_s,
\label{eq:FullGaussianOptimization}
\eea
where $\vec d$ and $\Cov$ are the first moments and the covariance matrix of the probe (Appendix~\ref{sec:GaussianParametrization}). The last two constraints, with a symplectic matrix $\mathcal T$, restrict the search to pure states. Since every pure Gaussian state with zero mean field can be prepared by squeezers and a passive network (Appendix~\ref{sec:GaussianParametrization}), the search over such states with $K$ squeezed wavefronts reduces to
\begin{equation}
\begin{aligned}
\underset{V, \vec r}{\text{minimize}}\quad & C(V,\vec r)=\Tr\left[\mathcal F^Q(V,\vec r)^{-1}\right]\\
\text{subject to}\quad & V^\dagger V=\id_K,\qquad \sum_{\alpha=1}^{K}\sinh^2r_\alpha=\bar n,
\end{aligned}
\label{eq:FixedRankOptimization}
\end{equation}
in which purity holds automatically. For the displaced family of \cref{eq:DisplacedRankKGaussianProbe}, the displacement $\boldsymbol\beta$ is an additional variable, and the budget includes the coherent photons. The QFIM of a zero-displacement probe follows in closed form from \cref{eq:QFIMMetric} and the two-point functions of the probe (\cref{eq:SuppWickCovariance,eq:SuppFixedKNM}). We minimize $C$ on the space of complex matrices satisfying the orthonormality constraint $V^\dagger V=\id_K$, together with the allocation of the budget, using a Riemannian L-BFGS method with analytic gradients~\cite{Absil2008}. Each run returns the wavefronts $V$, the squeezing parameters $\vec r$, the QFIM, the Berry curvature, and the cost $C$, and the rank $K$ is then increased step by step to determine the operational rank $K_{\rm rep}$ (\cref{sec:Results}). The initial states comprise structured wavefronts from the sensitivity subspace spanned by the dominant eigenvectors of $Q_{\rm tot}^2=\sum_\mu Q_\mu^2$, random states, and the probes obtained from the asymptotic objective of \cref{eq:AsymptoticOptimization}. The structured wavefronts generalize the dominant GWS eigenchannels of the single-parameter problem.

Each search point draws $7$ structured and $4$ random states from the $32$-dimensional sensitivity subspace of $Q_{\rm tot}^2$, $28$ random full-space states, and $8$ low-cost states selected from $8192$ random full-space candidates. All $47$ states receive $30$ screening iterations, after which the $8$ lowest-cost candidates continue to a limit of $400$ iterations. Endpoint acceptance uses $10^{-5}$ for both reported gradient norms as an operational numerical stopping tolerance rather than evidence of global optimality. All $60$ scan endpoints and the four task-specific searches pass this rule.

Rank continuation carries each accepted rank-$K$ state into the rank-$(K{+}1)$ search, so the running cost envelope is nested. A separate warm-start diagnostic uses $5\times 10^{-4}$ as an operational comparison tolerance for $57$ adjacent-point checks. The largest observed relative difference is $4.9\times 10^{-11}$. These states never seed the reported searches, and scalar agreement does not establish a common basin.

The probes were cross-checked with an independent implementation of the cost and of its gradient by automatic differentiation, using L-BFGS on an unconstrained parametrization of $V$ (orthonormalized by a Cholesky factorization) and of the photon fractions. Warm starts reproduce the stored probes, and rank continuation up to $K=4$ ($K=5$ for the ellipse), with three continuation seeds, four structured and two random starts per rank, yields the rank dependence summarized in \cref{subsec:FixedBudgetResults}: up to these ranks, additional squeezed wavefronts lower the best-found cost by only $0.49\%$, $0.02\%$, $0.33\%$, and $0.94\%$ for the clean circle, the circle in disorder, the complex shape, and the ellipse, respectively, whereas the best ellipse probe with two squeezed wavefronts costs $21\%$ more than that with three. For the ellipse task, the lowest cost at $K=3$, $2.8814\times10^{-5}$ (\cref{tab:ScenarioComparison}), was obtained by refining at $\bar n_0$ the probe of the asymptotic objective, \cref{eq:AsymptoticOptimization}. Rank continuation from the best two-wavefront probe reached a slightly higher cost, $2.8933\times10^{-5}$. The same minimum was also found from generic starts in an independent re-implementation, so it does not hinge on this seed.

The cross-checks at other mode numbers use the same objective with data-set-specific search parameters. With the probe held fixed, the measurement is optimized within one of three families: a general readout network acting on all output modes, the tangent-space readout of the squeezed and tangent modes of \cref{subsec:ProbeFamilies}, or the inverse preparation alone ($U_{\rm r}=\id$) with optimized LO phases. These measurement optimizations, used in \cref{subsec:OptimalMeasurements}, are repeated from three starting points.

\subsection{Parameter scans of the centered circular scatterer}
\label{sec:AppendixScans}

\begin{figure}[H]
\centering
\includegraphics[width=0.70\linewidth]{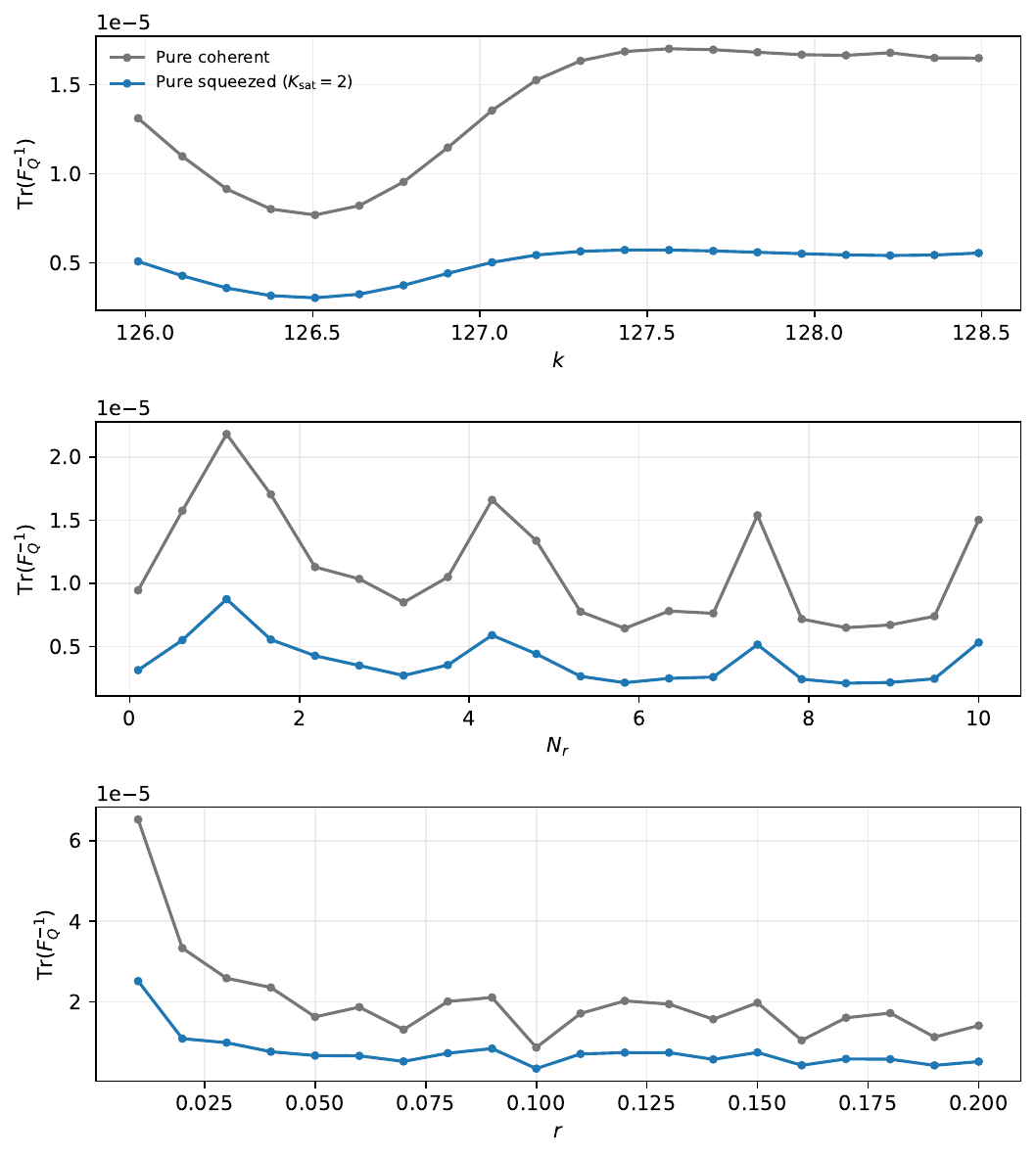}
\caption{The cost $C=\Tr[(\mathcal F^Q)^{-1}]$ at all sixty scan points for $\bar n_0=\sinh^2(1)$, for a single circular scatterer at the center of the waveguide probed through $80$ input modes. The vertical axis of each panel shows $C$ on a linear scale, and from top to bottom the horizontal axes are the wavenumber $k$, the refractive index $N_r$, and the scatterer radius $r$. Gray curves show the certified coherent reference and blue curves the $K=2$ zero-displacement squeezed probe. Lines are guides to the eye only. Between neighboring points of the $N_r$ scan, the optical phase accumulated across the target changes by about $13$~rad, so that this scan samples effectively independent configurations.}
\label{fig:AllScans80}
\end{figure}

As additional tests, we perform three $20$-point scans of the simplest task, the localization $(x,y)$ of a single circular scatterer at the center of the waveguide, with $80$ input modes and at the budget $\bar n_0$. They vary the wavenumber $k$, the refractive index $N_r$ of the scatterer, and its radius $r$. All three scans use the protocol of Appendix~\ref{sec:SuppProtocol} with $K=2$ and independent initializations, but without rank continuation, so no operational rank is assigned to the scan points. As \cref{fig:AllScans80} shows, the squeezed cost lies below the coherent cost at all $60$ points.

\subsection{Cross-checks at different mode numbers}
\label{sec:AppendixCrossChecks}

Independent data sets with different numbers of input modes provide checks on the cost ordering of the $80$-mode results. \Cref{tab:CrossChecks} lists the quantum gain at the operational rank and, where the probe is available, the performance of the homodyne readout of \cref{subsec:OptimalMeasurements}. Since the normalization of the stored generators differs between the data sets, we compare only the gains, which do not depend on it. The four-parameter $60$-mode task requires more than two squeezed wavefronts for every tested reporting tolerance. Its operational rank is four for tolerances below $1.4\%$ and three above.

\begin{table}[!htbp]
\centering
\caption{Checks on independent data sets at $\bar n_0=\sinh^2(1)$: quantum gain $C_{\rm coh}/C_{\rm sq}$ at the operational rank $K_{\rm rep}$, and ratio of the homodyne cost to the QFIM cost for the closed-form setting of \cref{eq:PhaseLaw} and for the optimized tangent-space readout of $m$ modes.}
\label{tab:CrossChecks}
\small
\setlength{\tabcolsep}{5pt}
\begin{tabular}{lccccc}
\toprule
Data set & $\Bth$ & Gain & $K_{\rm rep}$ & Closed form & Optimized ($m$) \\
\midrule
Clean circle, $20$ modes & $(x,y)$ & $2.87$ & $2$ & $1.0473$ & $1.0000$ ($6$) \\
Circle in disorder, $100$ modes & $(x,y)$ & $2.77$ & $2$ & $1.0393$ & $1.0000$ ($6$) \\
Ellipse in disorder, $60$ modes & $(x,y)$ & $2.77$ & $2$ & $1.0345$ & $1.0000$ ($6$) \\
Ellipse in disorder, $60$ modes & $(x,y,a,b)$ & $1.67$ & $4$ & $1.2387$ & $1.0033$ ($20$) \\
\bottomrule
\end{tabular}
\end{table}

For the three localization data sets, the optimized six-mode readout attains the QFIM to numerical precision, as for the $80$-mode probes. The four-parameter $60$-mode probes are the only ones in this work with appreciable curvature, $\eta=2.8\times10^{-2}$ for $K=4$ and $2.7\times10^{-2}$ for $K=5$. For both, the full tangent-space readout ($20$ and $25$ modes, respectively) comes within $0.33\%$ of the QFIM cost, whereas detecting only the $5$ squeezed ports and the $4$ dominant tangent ports of the rank-five probe gives a cost ratio of $1.028$. Because no measurement can beat the Holevo bound, these readouts confine the Holevo bound of these probes to $C\leq C_{\rm H}\leq1.0034 C$, well inside the general window $C_{\rm H}\leq(1+2\eta) C$ of \cref{eq:HolevoSandwich}.

\section{Pair-creation matrix and structure of the selected probes}
\label{sec:ProbeStructure}

Here we present more details and a visualization of the optimal probe states and their structure.
A pure zero-displacement Gaussian state can be written in terms of a complex symmetric pair-creation matrix $Z$ as
\be
\ket{\psi_Z}
= \det(\id-Z^\dagger Z)^{1/4}
\exp\left[-\tfrac{1}{2}\sum_{i,j=1}^{N}Z_{ij}\hat a_i^\dagger\hat a_j^\dagger\right]\ket{\mathbf 0},
\label{eq:SuppPsiZ}
\ee
where $Z=Z^{T}$ and all singular values of $Z$ are smaller than one, and in particular for our fixed-rank family we have
\be
Z = V\diag(\tanh r_1,\ldots,\tanh r_K)V^{T},
\label{eq:SuppZFixedRank}
\ee
so that $\mathrm{rank}Z$ equals the number of nonzero squeezing parameters.
The entry $Z_{ij}$ is the amplitude for a photon pair shared by channels $i$ and $j$.
In this decomposition, the two-point functions are given by
\bea
\mathcal N&=Z^\dagger Z\left(\id-Z^\dagger Z\right)^{-1},\\
\mathcal P&=-Z\left(\id-Z^\dagger Z\right)^{-1} .
\label{eq:SuppZToNM}
\eea

\begin{figure}[!htbp]
\centering
\includegraphics[width=\linewidth,height=0.79\textheight,keepaspectratio]{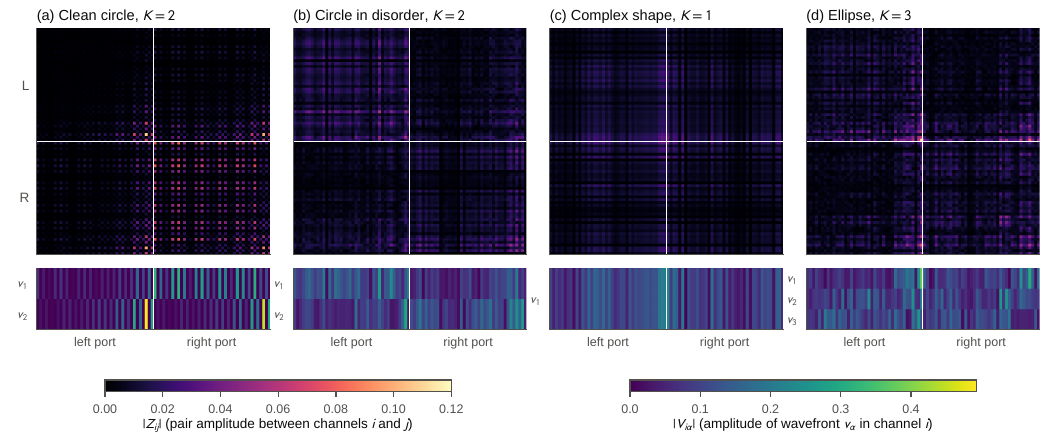}
\caption[Matrix $Z$ and squeezed collective modes of the selected probes.]{Magnitudes of the complex symmetric pair-creation matrix $Z=V\diag(\tanh r_1,\ldots,\tanh r_K)V^T$ (top of each panel) and of the squeezed collective modes (bottom, one row per mode $v_\alpha$) of the probes of \cref{tab:ScenarioComparison}, at $\bar n_0=\sinh^2(1)$. Panels (a)--(d) correspond to the clean circular target, the circular target in disorder, the complex-shaped target in disorder, and the elliptical target in disorder. Channels are ordered by port (left, right) and, within each port, by transverse mode index. White lines separate the ports.}
\label{fig:OptimalProbeZAndV}
\end{figure}

\begin{figure}[t]
\centering
\includegraphics[width=\linewidth]{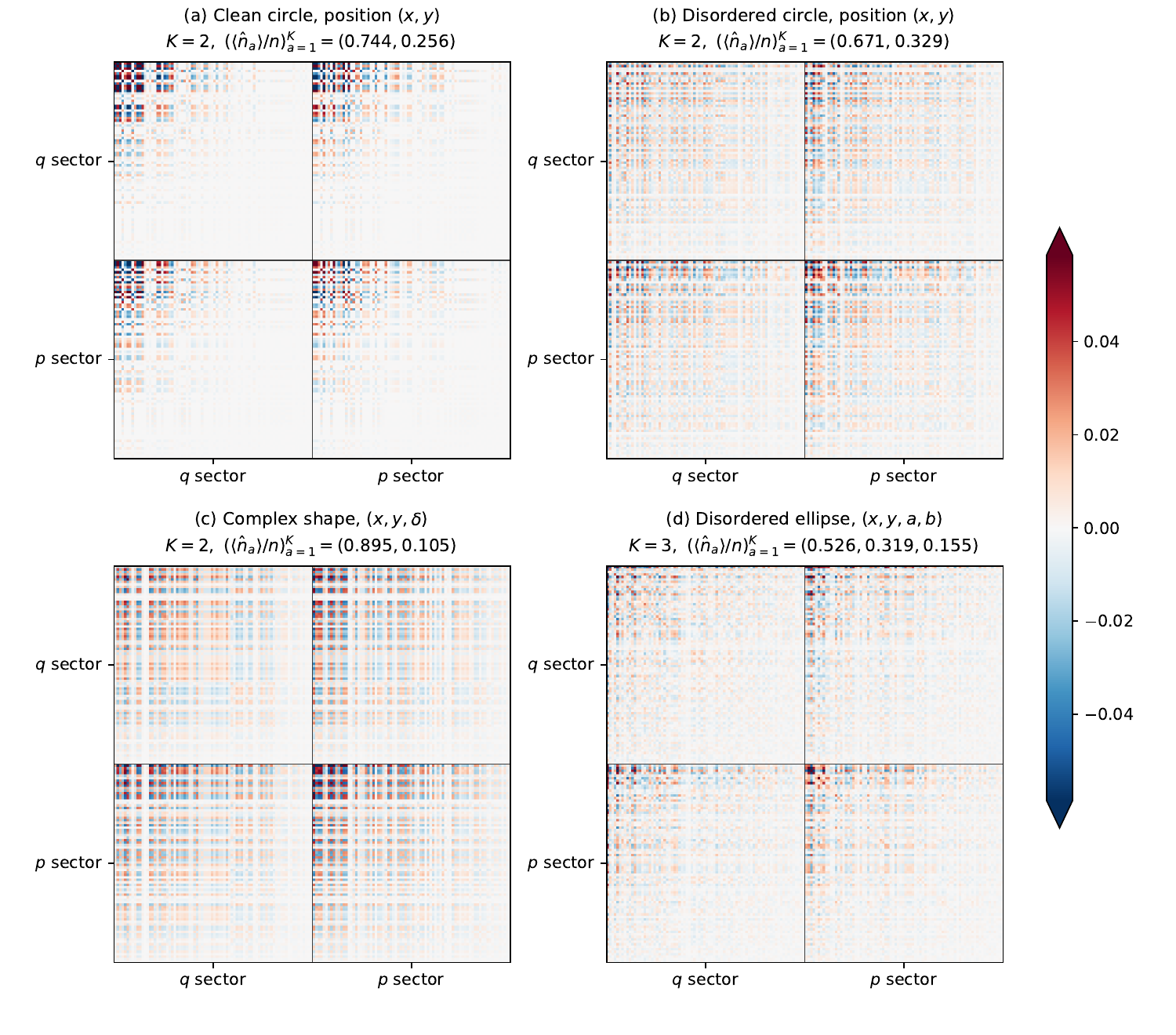}
\caption[Leading physical-basis covariance coefficients for four zero-displacement squeezed probes.]{Leading physical-basis covariance coefficient $\Cov^{(1)}=\lim_{\bar n\to \infty}\Cov_{\rm probe}(\bar n)/\bar n$ for the four zero-displacement squeezed probes of \cref{tab:ScalableConstructions}, with the fixed photon-number fractions of \cref{eq:ScalableAllocation}. Each panel shows the full $160\times 160$ matrix after sorting the physical channels by decreasing $w_j=\Cov^{(1)}_{q_jq_j}+\Cov^{(1)}_{p_jp_j}$, with the same permutation applied to the $q$ and $p$ sectors.}
\label{fig:ProbeCovariance}
\end{figure}

\Cref{fig:OptimalProbeZAndV} shows $|Z|$ and the squeezed collective modes of the four probes of \cref{tab:ScenarioComparison}, and \cref{fig:ProbeCovariance} the leading physical-basis covariance coefficient of the four probes of \cref{tab:ScalableConstructions}. In the basis of the squeezed collective modes the vacuum-subtracted covariance is diagonal: each occupied mode contributes one quadrature suppressed below the vacuum level and the conjugate quadrature raised above it. The passive network maps this pattern to the physical input basis, where diagonal entries below the vacuum level mark local squeezing of individual channels and off-diagonal entries record the intermode correlations created when the collective modes are distributed over the channels. For a rank-$K$ probe the vacuum-subtracted covariance is supported on a phase-space subspace of dimension at most $2K$, so the dense appearance of the physical-basis matrices is generated by only one to three collective wavefronts. If $u_i(\vec r_\perp)$ denotes the transverse profile of input channel $i$ at the reference plane of its port, the $\alpha$-th squeezed collective wavefront has the profile
\be
v_\alpha(\vec r_\perp)
=\sum_{i=1}^{N}V_{i\alpha}u_i(\vec r_\perp),
\label{eq:SpatialWavefrontSynthesis}
\ee
from which real-space intensity patterns of the probes can be synthesized with the finite-element model.

\FloatBarrier
\section{Photon-number scaling and coherent benchmark}
\label{sec:SuppScaling}

In this appendix, we decompose the QFIM of zero-displacement probes exactly into contributions of the squeezed wavefronts and of their vacuum complement, and we use this decomposition to derive the photon-number scaling discussed in \cref{subsec:PhotonScaling}, namely the leading coefficient $\mathcal F^{(2)}$ of \cref{eq:LeadingQFIM} and the asymptotic cost of \cref{eq:HeisenbergScaling}. We then certify that the coherent benchmark $C_{\rm coh}$ of \cref{eq:CoherentReferenceCost} is a global optimum and that it bounds the cost of every classical probe with the same mean photon number.

\subsection{Exact QFIM decomposition and photon-number scaling}

For the zero-displacement fixed-rank family of \cref{eq:FixedKGaussianProbe}, write $h_\mu=V^\dagger Q_\mu V=A_\mu+iB_\mu$, where $A_\mu$ is real symmetric and $B_\mu$ is real antisymmetric. Let $w_{\mu\alpha}=(\id-VV^\dagger)Q_\mu v_\alpha$ describe the coupling of each squeezed mode to the vacuum complement. Substitution of the moments in \cref{eq:SuppFixedKNM} into \cref{eq:SuppWickCovariance}, followed by separation of the squeezed-subspace block from its complement, gives
\bea
\mathcal F^Q_{\mu\nu}
&=2\sum_{\alpha,\beta=1}^{K}\sinh^2(r_\alpha+r_\beta)(A_\mu)_{\alpha\beta}(A_\nu)_{\alpha\beta}\\
&\mathrel{\phantom{=}}+2\sum_{\alpha,\beta=1}^{K}\sinh^2(r_\alpha-r_\beta)(B_\mu)_{\alpha\beta}(B_\nu)_{\alpha\beta}\\
&\mathrel{\phantom{=}}+4\sum_{\alpha=1}^{K}\sinh^2 r_\alpha\mathrm{Re}\left(w_{\mu\alpha}^\dagger w_{\nu\alpha}\right).
\label{eq:SuppExactDecomposition}
\eea
This decomposition is exact at every budget, which we confirmed numerically
for all probes of this work. Its three terms are the active-symmetric, active-antisymmetric, and vacuum-tangent contributions. Under the fixed-fraction scaling $\sinh^2 r_\alpha=\bar n f_\alpha$ of \cref{eq:ScalableAllocation}, $\sinh^2(r_\alpha+r_\beta)=4\bar n^2 f_\alpha f_\beta+\mathcal O(\bar n)$, whereas $\sinh^2(r_\alpha-r_\beta)=\mathcal O(1)$. The vacuum-tangent term is exactly $4\bar n\sum_\alpha f_\alpha\mathrm{Re}(w_{\mu\alpha}^\dagger w_{\nu\alpha})$. The order-$\bar n$ part of the active-symmetric term combines with the vacuum-tangent term to form $\mathcal F^{(1)}$. The active-antisymmetric term is of order one. It follows that $\mathcal F^{(2)}_{\mu\nu}=8\sum_{\alpha\beta}f_\alpha f_\beta(A_\mu)_{\alpha\beta}(A_\nu)_{\alpha\beta}$, which gives \cref{eq:LeadingQFIM}.

If $\mathcal F^{(2)}$ is positive definite, the Neumann expansion and its trace are
\bea
\left[\mathcal F^Q(\bar n)\right]^{-1}
&=\frac{1}{\bar n^{2}}\left[\mathcal F^{(2)}\right]^{-1} -\frac{1}{\bar n^{3}}\left[\mathcal F^{(2)}\right]^{-1}\mathcal F^{(1)}\left[\mathcal F^{(2)}\right]^{-1} +\mathcal O(\bar n^{-4}),\\
C(\bar n)
&=\Tr\left[\mathcal F^Q(\bar n)^{-1}\right] =\frac{\Tr\left[(\mathcal F^{(2)})^{-1}\right]}{\bar n^{2}}\left[1+\mathcal O(1/\bar n)\right].
\label{eq:SuppHeisenberg}
\eea
Each diagonal element of $[\mathcal F^Q(\bar n)]^{-1}$, and hence the bound for each parameter and for every fixed linear combination of parameters, therefore scales as $\bar n^{-2}$. The same holds for the cost $C$ and for any weighted cost $\Tr[\mathcal W(\mathcal F^Q)^{-1}]$ with a fixed positive-definite weight matrix $\mathcal W$, which makes the choice of parameter units explicit. Reoptimizing the probe at each budget can only lower these costs. In the single-parameter, single-mode case, \cref{eq:SuppWickCovariance} evaluates exactly to $\mathcal F^Q=8\lambda^2\bar n(\bar n+1)$ for a squeezed vacuum in an eigenchannel with eigenvalue $\lambda$, recovering the known result. For a coherent probe with a fixed wavefront, in contrast, the QFIM of \cref{eq:CoherentQFIMGeneral} is exactly linear in $\bar n$, so that the optimal coherent cost scales as $1/\bar n$ and the quantum gain of a full-rank probe grows linearly with $\bar n$.

Whether $\mathcal F^{(2)}$ has full rank depends on the task and on the probe. \Cref{fig:gain} shows the quantum gain of the probes discussed in \cref{subsec:PhotonScaling} when the budget is varied at a fixed probe shape. The full-rank probes optimized with \cref{eq:AsymptoticOptimization} approach the asymptote $\gamma\bar n$, whereas the probes with one squeezed wavefront fewer saturate. Among the latter is the single-wavefront complex-shape probe of \cref{tab:ScenarioComparison}, whose leading coefficient has rank one.

For the full-rank probes of \cref{tab:ScalableConstructions}, the exact cost approaches the leading term of \cref{eq:HeisenbergScaling} with relative corrections between $-2.0/\bar n$ and $-3.4/\bar n$, which we verified up to $\bar n=10^{9}$. At $\bar n=10^{3}$, these probes reduce the summed variance by factors between $500$ and $1400$ with respect to the coherent benchmark. For the clean circle, the circle in disorder, and the ellipse, they cost $2.5\%$, $0.5\%$, and $3.0\%$ more at $\bar n_0$ than the probes selected there (\cref{tab:ScenarioComparison}), and they win at large budgets by $6\%$, $1\%$, and $8\%$, respectively. For the complex shape, the two-wavefront probe costs $14\%$ more than the single-wavefront probe at $\bar n_0$, and the two probes cross at $\bar n\simeq11$, where both reach a gain of about $18$.

\subsection{Certification of the coherent benchmark}
\label{sec:SuppCoherent}

Since a passive network maps coherent states to coherent states, the minimization over the amplitude vector in \cref{eq:CoherentReferenceCost} covers all coherent probes. For a coherent probe with displacement $\alpha$, the QFIM is linear in the rank-one matrix $\rho=\alpha\alpha^\dagger$,
\be
\mathcal F^{Q,{\rm coh}}_{\mu\nu}[\rho]
=4\mathrm{Re}\Tr\left[Q_\mu Q_\nu\rho\right],
\label{eq:SuppCoherentQFIMrho}
\ee
with $\Tr\rho=\bar n$. Relaxing the rank-one constraint to $\rho\geq 0$ makes the feasible set convex. Since $\mathcal F$ is linear in $\rho$ and $\Tr[F^{-1}]$ is convex on positive definite matrices, the relaxed minimum lower-bounds the coherent minimum. In every reported task the relaxed minimum is attained by a rank-one $\rho$, so the value coincides with the best rank-one solution. A supporting-hyperplane check at the numerical optimum confirms global optimality within the relaxation: with $G=2\sum_{\mu\nu}[(\mathcal F^{Q,{\rm coh}})^{-2}]_{\mu\nu}(Q_\mu Q_\nu+Q_\nu Q_\mu)$, convexity gives the lower bound $C_{\rm coh}-(\bar n\lambda_{\max}(G)-\Tr[G\rho])$, which coincides with the reported values to a relative precision of $3\times10^{-7}$ or better. The reported coherent references are therefore certified over the full input space rather than best-found values.

The benchmark separates classical wavefront shaping from nonclassical resources. A multimode coherent state remains a product of coherent states under any passive mode transformation, its Glauber--Sudarshan $P$-function is positive, and conditioning on a specified total photon number yields a state in which all photons occupy the same effective single-particle mode. A passive network alone can redistribute photons among channels but cannot generate nonclassicality. The nonclassical ingredients of the optimized probes are squeezed fluctuations and the intermode correlations created when the squeezed collective modes are distributed over the channels, which are present already for $K=1$.

The same certification applies to every classical state with a nonnegative $P$ representation. Let $\rho_{\rm cl}=\int P(\boldsymbol\alpha)\allowbreak\ket{\boldsymbol\alpha}\bra{\boldsymbol\alpha}\mathrm d\boldsymbol\alpha$, where $P\geq 0$ is normalized and parameter independent, and $\int P(\boldsymbol\alpha)\|\boldsymbol\alpha\|^{2}\mathrm d\boldsymbol\alpha=\bar n$. Convexity of the SLD quantum Fisher information and linearity of \cref{eq:SuppCoherentQFIMrho} in $\rho$ give $\mathcal F^{Q}(\rho_{\rm cl})\leq \mathcal F^{Q,{\rm coh}}[\bar\rho]$, where $\bar\rho=\int P(\boldsymbol\alpha)\boldsymbol\alpha\boldsymbol\alpha^{\dagger}\mathrm d\boldsymbol\alpha$. The conditions $\bar\rho\geq 0$ and $\Tr\bar\rho=\bar n$ make $\bar\rho$ feasible for the coherent relaxation. For an invertible QFIM, matrix inversion reverses the order and gives $\Tr[(\mathcal F^{Q}(\rho_{\rm cl}))^{-1}]\geq \Tr[(\mathcal F^{Q,{\rm coh}}[\bar\rho])^{-1}]\geq C_{\rm coh}$. Thus the certified coherent cost lower-bounds the entire nonnegative-$P$ family at the same budget. Homogeneity of \cref{eq:SuppCoherentQFIMrho} shows that this lower bound scales as $1/\bar n$, so the classical family cannot beat standard-quantum-limit cost scaling. The result assumes lossless passive photon-number-preserving encoding, a parameter-independent input, and a fixed total mean photon number in the sensing modes. It is an SLD-QFIM bound and makes no claim that the multiparameter bound is attainable.

\section{Homodyne identity for squeezed-mode outputs and tangent vacuum modes}
\label{sec:SuppMeasurement}

In this appendix, we derive the classical Fisher information of the homodyne readout of \cref{fig:protocol} and prove the identity of \cref{eq:HomodyneIdentity} for the closed-form setting on the squeezed outputs. We then describe the tangent vacuum modes that complete the optimized readout of \cref{subsec:OptimalMeasurements}.

\subsection{Homodyne Fisher information}

The measurement network maps the outgoing channel modes onto the detector modes $\hat{\vec b}=U_{\rm meas}\hat{\vec a}_{\rm out}$. The homodyne detector of mode $j$ interferes this mode with a strong LO of phase $\phi_j$ and records the quadrature
\be
\hat X_j(\phi_j)=\tfrac{1}{\sqrt2}\left(e^{-i\phi_j}\hat b_j+e^{i\phi_j}\hat b_j^\dagger\right).
\label{eq:HomodyneQuadrature}
\ee
For the zero-displacement probes, the single-setting homodyne outcomes are jointly Gaussian with zero mean and covariance matrix
\be
\Sigma^X_{jk}(\Bth)
= \tfrac{1}{2}\ex{\{\Delta\hat X_j(\phi_j),\Delta\hat X_k(\phi_k)\}}_{\Bth}.
\label{eq:SuppHomodyneCovariance}
\ee
The classical Fisher-information matrix of this Gaussian model is~\cite{Kay1993Fundamentals,PoratFriedlander1986,Monras2006Optimal,Oh2019}
\be
\mathcal F^{\rm C}_{\mu\nu}
= \tfrac{1}{2}\Tr\left[(\Sigma^X)^{-1}\left(\partial_\mu \Sigma^X\right)(\Sigma^X)^{-1}\left(\partial_\nu \Sigma^X\right)\right].
\label{eq:SuppHomodyneCFI}
\ee
The measurement parameters $(U_{\rm meas},\{\phi_j\})$ are either fixed analytically, as in the closed-form setting of \cref{eq:PhaseLaw}, or optimized numerically by minimizing $\Tr[(\mathcal F^{\rm C})^{-1}]$ (\cref{subsec:OptimalMeasurements}).

\subsection{Exact squeezed-output identity}

In the homodyne setting of \cref{eq:PhaseLaw}, $U_{\rm meas}$ maps the output back to the preparation-mode basis at the known operating point, and only the $K$ squeezed-mode outputs are detected. In the quadrature ordering $(q_1,\ldots,q_K,p_1,\ldots,p_K)$ of these modes, the probe covariance, the real phase-space generator $\Lambda_\mu$ associated with $h_\mu=A_\mu+iB_\mu$, and the covariance derivative are
\bea
\Gamma_0
&=\frac{1}{2}\diag\left(e^{-2r_1},\ldots,e^{-2r_K},e^{2r_1},\ldots,e^{2r_K}\right),\\
\Lambda_\mu
&=\begin{pmatrix}-B_\mu&-A_\mu\\A_\mu&-B_\mu\end{pmatrix},\\
\partial_\mu\Gamma
&=\Lambda_\mu\Gamma_0+\Gamma_0\Lambda_\mu^{T}.
\label{eq:SuppActiveQuadrature}
\eea
Let $\mathcal C_\phi=\diag(\cos\phi_1,\ldots,\cos\phi_K)$, $\mathcal S_\phi=\diag(\sin\phi_1,\ldots,\sin\phi_K)$, and $R_\phi=(\mathcal C_\phi\;\mathcal S_\phi)$. The detected covariance is $\Sigma^X=R_\phi\Gamma R_\phi^T$. With $\tau_\alpha=e^{-2r_\alpha}$ and $\tan\phi_\alpha=\tau_\alpha$, its value and derivative at the operating point are
\bea
\Sigma^X_{\alpha\beta}
&=\delta_{\alpha\beta}\frac{\tau_\alpha}{1+\tau_\alpha^2}\\
&=\frac{\delta_{\alpha\beta}}{2\cosh(2r_\alpha)},\\
\partial_\mu\Sigma^X_{\alpha\beta}
&=-\frac{1-\tau_\alpha \tau_\beta}{\sqrt{(1+\tau_\alpha^2)(1+\tau_\beta^2)}}(A_\mu)_{\alpha\beta}.
\label{eq:SuppActiveOutcome}
\eea
The detected variance, $1/(2\cosh2r_\alpha)$, stays within a factor of two of the squeezed level $e^{-2r_\alpha}/2$. All terms containing $B_\mu$ cancel from the derivative. The sign follows from $\partial_\mu\hat U=i\hat U\hat Q_\mu$, so that a positive diagonal element of $A_\mu$ rotates the squeezed quadrature toward the LO and lowers the detected variance [\cref{fig:homodyne}(b,c)]. Diagonal elements of $A_\mu$ thus change the variances of the individual records and off-diagonal elements their cross-covariances [\cref{fig:homodyne}(d)]. Substitution into \cref{eq:SuppHomodyneCFI} gives
\bea
\mathcal F^{\rm C}_{\mu\nu}
&=\frac{1}{2}\sum_{\alpha,\beta=1}^{K}
\frac{(1-\tau_\alpha \tau_\beta)^2}{\tau_\alpha \tau_\beta}
(A_\mu)_{\alpha\beta}(A_\nu)_{\alpha\beta}\\
&=2\sum_{\alpha,\beta=1}^{K}\sinh^2(r_\alpha+r_\beta)
(A_\mu)_{\alpha\beta}(A_\nu)_{\alpha\beta}.
\label{eq:SuppActiveIdentity}
\eea
This is the active-symmetric ($A_\mu$-dependent) term of \cref{eq:SuppExactDecomposition} and is the identity stated in \cref{eq:HomodyneIdentity}. A direct numerical evaluation of \cref{eq:SuppHomodyneCFI} for the probes of this work reproduces it to machine precision. For a single mode with a phase-rotation generator of eigenvalue $\lambda$, the result is $2\lambda^2\sinh^2(2r)$, which equals the quantum Fisher information $8\lambda^2\bar n(\bar n+1)$ of the state. The omitted active-antisymmetric and vacuum-tangent terms are of order one and $\bar n$, respectively, so the homodyne and quantum Fisher-information matrices have the same $\bar n^2\mathcal F^{(2)}$ leading term. When $\mathcal F^{(2)}$ is positive definite, their inverse-Fisher bounds agree up to relative corrections of order $\bar n^{-1}$.

\subsection{Tangent vacuum modes}

Let $\mathcal V=\mathrm{span}\{v_1,\ldots,v_K\}$ be the squeezed subspace of the probe and $P_\perp$ the projector onto its orthogonal complement. A small parameter change acts on the occupied modes through the generators, and the components
\be
w_{\mu\alpha}
=P_\perp Q_\mu v_\alpha,
\label{eq:SuppTangentLeak}
\ee
for $\mu=1,\ldots,p$ and $\alpha=1,\ldots,K$, describe the part of the local response that leaks out of the squeezed subspace into the vacuum complement. Orthonormalizing $\{w_{\mu\alpha}\}$, the same vectors as in Appendix~\ref{sec:SuppScaling}, yields at most $pK$ tangent vacuum modes. After the inverse network $U_{\rm p}^\dagger S^\dagger(\Bth_0)$, the light scattered out of squeezed port $\alpha$ populates the mode whose creation operator is $\sum_l u_l\hat b_l^\dagger$, with $u=U_{\rm p}^\dagger w_{\mu\alpha}$ and $\hat b_l$ the output ports of the inverse network. The detected tangent mode is therefore $\hat c=\sum_l u_l^\ast\hat b_l$. Homodyne detection of these modes, in addition to the $K$ squeezed-mode outputs, provides sensitivity to the vacuum-tangent term in \cref{eq:SuppExactDecomposition}, through correlations between the records of the squeezed and the tangent ports. This term is of order $\bar n$. It is subleading for positive-definite $\mathcal F^{(2)}$. In directions of $\ker\mathcal F^{(2)}$ with nonzero vacuum coupling, it gives the leading information, as for the one-wavefront complex-shape probe. The mode-matching network $U_{\rm r}$ and the LO phases are optimized within the subspace of the $K$ squeezed and $n_{\rm t}\leq pK$ tangent ports. Because only the $2(K+n_{\rm t})$-dimensional reduced covariance matrix and its derivatives enter \cref{eq:SuppHomodyneCFI}, this optimization is inexpensive. We parametrize $U_{\rm r}=\exp(iH)$ with Hermitian $H$ and use exact gradients obtained by automatic differentiation. For the probes of \cref{fig:efficiency}, the relative deviation of the optimized readout from the QFIM cost is below $10^{-7}$ at $\bar n_0$ and below $3\times10^{-5}$ for all budgets between $\bar n=0.1$ and $10^{3}$, limited by the convergence of the optimization.

\bibliography{reference}

\end{document}